\pdfoutput=1
\documentclass[11pt,a4paper]{article}

\usepackage[margin=1in]{geometry}
\usepackage[T1]{fontenc}
\usepackage[utf8]{inputenc}
\usepackage{lmodern}
\usepackage{microtype}
\usepackage{amsmath,amssymb,amsthm}
\usepackage{booktabs,tabularx,array}
\usepackage[shortlabels]{enumitem}
\usepackage[ruled]{algorithm}
\usepackage{tikz}
\usetikzlibrary{arrows.meta,calc}
\usepackage{fancyhdr}
\usepackage{titlesec}
\usepackage[colorlinks=true,linkcolor=blue!55!black,citecolor=blue!55!black,urlcolor=blue!55!black]{hyperref}
\usepackage{orcidlink}

\hypersetup{
  pdftitle={Burning Simple Polygons in Near-Cubic Time},
  pdfauthor={Ali Sadafi, Mehdi Vares, Mohammad Amin Koohi},
  pdfkeywords={Polygon burning, geodesic k-center, simple polygons, dynamic programming, range minimum query, symbolic perturbation}
}

\fancypagestyle{plain}{%
  \fancyhf{}
  \fancyfoot[C]{\small\thepage}
  
}

\titleformat{\section}{\large\bfseries}{\thesection}{0.75em}{}
\titleformat{\subparagraph}[runin]{\normalfont\normalsize\bfseries}{\thesubparagraph}{0em}{}
\titlespacing*{\subparagraph}{0pt}{1.0ex plus 0.4ex minus 0.2ex}{0.6em}

\makeatletter
\newcommand{\proofsubparagraph}{\@ifstar\@proofsubparagraph\@proofsubparagraph}
\newcommand{\@proofsubparagraph}[1]{\par\medskip\noindent\textbf{#1}\hspace{0.5em}}
\makeatother

\setlist[enumerate]{topsep=3pt,itemsep=2pt,parsep=0pt}
\setlist[itemize]{topsep=3pt,itemsep=2pt,parsep=0pt}

\newtheorem{theorem}{Theorem}
\newtheorem{lemma}[theorem]{Lemma}
\newtheorem{corollary}[theorem]{Corollary}
\newtheorem{proposition}[theorem]{Proposition}

\DeclareMathOperator{\Vor}{Vor}
\DeclareMathOperator{\DEC}{DEC}
\DeclareMathOperator{\opt}{opt}
\DeclareMathOperator{\pos}{pos}
\DeclareMathOperator{\DP}{DP}
\DeclareMathOperator{\Base}{Base}
\DeclareMathOperator{\FAR}{FAR}
\DeclareMathOperator{\SPM}{SPM}
\DeclareMathOperator{\std}{st}
\DeclareMathOperator{\Verts}{Vert}

\begin{document}

\thispagestyle{plain}
\begin{center}
  \rule{\linewidth}{0.8pt}\\[0.9em]
  {\LARGE\bfseries Burning Simple Polygons in Near-Cubic Time\par}
  \vspace{0.6em}
  \rule{\linewidth}{0.4pt}\\[1.1em]
  \begin{tabular}{@{}c@{\quad}c@{\quad}c@{}}
    \textbf{Ali Sadafi}\,\orcidlink{0009-0006-0467-4856}$^{*}$ &
    \textbf{Mehdi Vares}\,\orcidlink{0009-0008-2933-0114} &
    \textbf{Mohammad Amin Koohi}\,\orcidlink{0009-0007-7873-5153} \\
    \footnotesize Dept.\ of Computer Science & \footnotesize Dept.\ of Computer Science & \footnotesize Dept.\ of Computer Engineering \\
    \footnotesize Shahed University & \footnotesize University of Tehran & \footnotesize Sharif University of Technology \\
    \footnotesize Tehran, Iran & \footnotesize Tehran, Iran & \footnotesize Tehran, Iran \\
    \footnotesize \texttt{sadafi.research@gmail.com} & \footnotesize \texttt{meh.vares@gmail.com} & \footnotesize \texttt{m.amin.koohi@gmail.com}
  \end{tabular}\\[0.7em]
  {\footnotesize $^{*}$Corresponding author.\quad December 2026}
\end{center}
\vspace{0.3em}

\begin{abstract}
Given an $n$-vertex simple polygon $P$ and an integer $1 \le k \le n$, the \emph{polygon burning} (vertex-constrained geodesic $k$-center) problem seeks at most $k$ vertices of $P$ minimizing the maximum geodesic distance from any point in $P$ to the nearest chosen vertex. Bruss, Evans, and Li (CCCG 2024) gave the first polynomial-time algorithm for general simple polygons, running in $O(n^7)$ time and $O(n^6)$ space. On an exact real-RAM, we improve this to $O(n^3 \log^2 n)$ time for simple polygons in strict general position and $O(n^3 \log n)$ time for convex polygons without general-position assumptions, both in $O(n^3)$ space. Our approach reduces optimization to a decision problem, accelerates coverage tests with 1D range minimum queries, exploits a bisector sign-change property to speed up the dynamic program, and uses symbolic power-diagram perturbation to handle degeneracies in convex polygons. We also give an $O(kn^2)$-space fixed-radius decision algorithm with witness reconstruction, solve the $k=2$ case for arbitrary simple polygons in $O(n^2 \log^2 n)$ time ($O(n^2 \log n)$ for convex polygons) and $O(n^2)$ space, and analyze degeneracies in nonconvex polygons.
\end{abstract}


\noindent\textbf{ACM CCS:} Theory of computation $\to$ Computational geometry; Dynamic programming.

\section{Introduction}\label{sec:intro}

Given a simple polygon $P$ with $n$ clockwise vertices $V=(v_0,\dots,v_{n-1})$ and $1 \le k \le n$, \emph{polygon burning} seeks $U \subseteq V$ with $|U| \le k$ minimizing $\max_{q \in P} d(U,q) = \max_{q \in P} \min_{u \in U} d(u,q)$, where $d(u,q)$ is the length of the shortest geodesic path $\pi(u,q) \subset P$---equivalently, covering $P$ (boundary and interior) with $k$ minimum-radius geodesic disks centered at vertices of $P$.

\subparagraph*{Related Work.}
Inspired by graph burning~\cite{BJR16} and facility location, Evans and Lin~\cite{EL22} introduced polygon burning (simultaneous ignition at $k$ vertices; by contrast, geometric point and anywhere burning~\cite{KMM22} ignite sources sequentially over discrete rounds), proved it NP-hard for domains with holes, gave a $3$-approximation with holes, and gave an $O(kn^2)$-time exact algorithm for \emph{sliceable} convex polygons. For \emph{continuous} geodesic $k$-center ($U \subset P$ unrestricted), $k=1$ was solved in $O(n \log n)$~\cite{PSR89} and $O(n)$ time~\cite{Ahn16}; for $k=2$, Oh, De Carufel, and Ahn~\cite{ODCA18} gave an $O(n^2 \log^2 n)$-time algorithm covering $P$ (continuous optima need not lie at vertices, and rounding need not preserve optimality), while Oh, Bae, and Ahn~\cite{OBA19} covered a finite point set inside $P$.\footnote{Bruss, Evans, and Li~\cite{BEL24} cite Cho et al.~\cite{COWX24} as an $O(n \log n)$ geodesic $2$-center algorithm in simple polygons, whereas~\cite{COWX24} solves the planar Euclidean $2$-center problem for $n$ points.} For unit-radius unrestricted centers, Browne and Kasthurirangan~\cite{BK26} gave a $9$-approximation for covering $P$; Tkachenko and Wang~\cite{TW25} solved discrete $k$-center for convex-position points covering only the finite point set. Our subroutines use shortest-path maps~\cite{GHLST87}, $O(\log n)$ shortest-path queries~\cite{GH89}, geodesic Voronoi diagrams~\cite{Aro89,PL98}, $O(\log^2 n)$ Voronoi-vertex queries~\cite{Liu20,OA20}, and $O(n + m \log m)$ diagram construction~\cite{Oh19}. For general simple polygons and arbitrary $k \le n$, Bruss, Evans, and Li~\cite{BEL24} gave the first polynomial-time algorithm in $O(n^7)$ time and $O(n^6)$ DP entries (\S3.5 of~\cite{BEL24}), invoking their \emph{Enclosed Region Algorithm (ERA)} over $O(n^3)$ final burn points.

\begin{table}[t]
\centering
\caption{Exact bounds for burning $n$-vertex polygons on an exact real-RAM. Proposition~\ref{prop:space} decides whether $k$ vertices suffice for fixed radius $t$ and recovers a minimum-cardinality witness for $k \ge 1$ ($O(n^2)$ for $k=1$).}
\label{tab:summary}
\scriptsize
\setlength{\tabcolsep}{2.5pt}
\begin{tabularx}{\textwidth}{@{}l l l >{\raggedright\arraybackslash}X@{}}
\toprule
\textbf{Setting} & \textbf{Time} & \textbf{Space} & \textbf{Assumptions / Primitives} \\
\midrule
Sliceable convex~\cite{EL22} & $O(kn^2)$ & $O(kn\!+\!n^2)$ & Elementary ($O(kn)$ states, $O(n^2)$ cache) \\
General simple~\cite{BEL24} & $O(n^7)$ & $O(n^6)$ & Oh~\cite{Oh19}, Guibas--Hershberger~\cite{GH89} \\
\midrule
Simple (Thm.~\ref{thm:main}(1)) & $O(n^3\log^2 n)$ & $O(n^3)$ & Strict gen.\ pos.; \cite{Liu20,OA20,GH89,GHLST87}, RMQs~\cite{BFC00} \\
Simple (Thm.~\ref{thm:main}(2)) & $O(n^4)$ & $O(n^3)$ & Strict gen.\ pos.; \cite{BEL24} primitives (\cite{Oh19,GH89}), RMQs~\cite{BFC00} \\
Convex (Thm.~\ref{thm:main}(3)) & $O(n^3\log n)$ & $O(n^3)$ & Arbitrary convex (no gen.\ pos.); power perturbation \\
$k=2$ (Prop.~\ref{prop:k2}) & $O(n^2\log^2 n)$ / $O(n^2\log n)$ & $O(n^2)$ & Arbitrary simple / convex; \cite{GHLST87} only \\
Fixed-$t$ (Prop.~\ref{prop:space}) & $O(n^3\log^2 n)$ / $O(n^3\log(k\!+\!1))$ & $O(kn^2)$ & Simple (strict g.p.) / arbitrary convex; inverted ($\FAR$) DP + wit. \\
\bottomrule
\end{tabularx}
\end{table}

\subparagraph*{Algorithmic Overview.}
Table~\ref{tab:summary} summarizes our bounds via four techniques: (1)~\emph{Parametric decoupling} (Section~\ref{sec:dec}, Theorem~\ref{thm:dec}): a first-exit split yields a monotone oracle $\DEC(t)$ called $O(\log n)$ times over $O(n^3)$ radii, with $O(n)$-time witness recovery. (2)~\emph{1D RMQs} (Lemma~\ref{lem:rmq}): $n$ 1D RMQs~\cite{BFC00} in $O(n^2)$ space answer coverage queries in $O(1)$ time. (3)~\emph{Sign-change and implicit sorting} (Section~\ref{sec:era}, Theorems~\ref{thm:sign} and~\ref{thm:main}, Corollary~\ref{cor:cmp}): $p$-independent child costs allow one $O(n)$ backward scan per pair, with bisector events sorted via an $O(\log n)$ comparator without tracing curves. (4)~\emph{State-value inversion} (Section~\ref{sec:ext}, Proposition~\ref{prop:space}): inverting capped cost along $b(a,b)$ gives $O(kn^2)$ fixed-$t$ decision and witness-recovery space. Symbolic power-diagram perturbation removes general position on arbitrary convex polygons (Theorem~\ref{thm:main}(3)), shortest-path maps solve $k=2$ on arbitrary simple polygons (Proposition~\ref{prop:k2}), and Section~\ref{sec:audit} discusses degeneracies and open problems.

\section{Preliminaries, Closed Regions, and Nesting}\label{sec:prelim}

We work on an exact real-RAM supporting arithmetic, square roots, and exact comparisons (including geodesic path-length sums), with no bit-complexity claim. Let $P$ have clockwise vertices $V=(v_0,\dots,v_{n-1})$. For $x,y \in \partial P$, let $\partial P(x,y)$ be the closed clockwise boundary arc from $x$ to $y$ ($\partial P(x,x)=\{x\}$), and $\partial P^\circ(x,y) = \partial P(x,y) \setminus \{x,y\}$. For $U \subseteq V$, let $\Vor(U)[u] = \{q \in P : d(u,q) \le d(v,q)\ \forall v \in U\}$ be the geodesic Voronoi cell of $u \in U$~\cite{Aro89}; if $u$ is weakly nearest to $q$, the triangle inequality makes $u$ weakly nearest along all of $\pi(u,q)$ (a \emph{burn path} in $\Vor(U)$). In the closed disk $P$, any two curves joining alternating boundary pairs intersect, even if they touch $\partial P$.

For distinct $a,b \in V$, let $b(a,b) = \{q \in P : d(a,q) = d(b,q)\}$. For nonconvex simple polygons (except in Lemma~\ref{lem:rmq}(1)--(2), Proposition~\ref{prop:k2}, and Section~\ref{sec:audit}), we assume \emph{strict general position}: (1)~no vertex is equidistant from two other vertices; (2)~no boundary point is equidistant from three vertices; and (3)~no point in $P$ is equidistant from four vertices. Then $b(a,b)$ is a simple $1$D curve meeting $\partial P$ only at two non-vertex endpoints $F_2[a,b] \in \partial P^\circ(a,b)$ and $F_2[b,a] \in \partial P^\circ(b,a)$~\cite[Lemma~3.22]{Aro89}, and (as also proved directly in Theorem~\ref{thm:sign}(2)) any three vertices have at most one equidistant point $F_3[a,b,c] \in \operatorname{int}(P)$. Following~\cite{BEL24}, we refer to vertices $V$, boundary bisector endpoints $F_2[a,b]$, and interior triple-equidistant points $F_3[a,b,c]$ as \emph{Type~I}, \emph{Type~II}, and \emph{Type~III} events, respectively. After $O(n)$ preprocessing, Lemma~1 of Liu~\cite{Liu20} (building on~\cite{OA20}) computes $F_2[a,b]$ or $F_3[a,b,c]$ in $O(\log^2 n)$ time.

\begin{figure}[t]
\centering
\begin{tikzpicture}[scale=0.64, >=Stealth]
\begin{scope}[shift={(0,0)}]
  \draw[thick, fill=gray!7] (0,0.4) -- (0.4,2.1) -- (1.6,2.85) -- (3.2,1.9) -- (2.9,0.2) -- (1.2,-0.3) -- cycle;
  \coordinate (u) at (0.4,2.1);
  \coordinate (vp) at (2.9,0.2);
  \coordinate (p) at (2.525,2.301);
  \fill[blue!13, opacity=0.75] (u) -- (1.6,2.85) -- (p) -- cycle;
  \fill[orange!18, opacity=0.75] (p) -- (3.2,1.9) -- (vp) -- cycle;
  \draw[thick, blue!70!black] (u) -- (p);
  \draw[thick, red!75!black] (vp) -- (p);
  \fill (u) circle (2.2pt) node[above left] {\footnotesize $u$};
  \fill (vp) circle (2.2pt) node[below right] {\footnotesize $v'$};
  \fill[red!75!black] (p) circle (2.3pt) node[above right, xshift=-2pt, yshift=1pt] {\footnotesize $p'=F_2[u,v']$};
  \node[font=\footnotesize, blue!60!black] at (1.55,2.52) {$R_u$};
  \node[font=\footnotesize, orange!75!black] at (2.86,1.45) {$A$};
  \node[font=\footnotesize] at (1.35,0.95) {$B$};
  \node[font=\footnotesize] at (1.65,-1.05) {(a) Top-level split in $\DEC(t)$};
\end{scope}

\begin{scope}[shift={(6.6,0)}]
  \draw[thick, fill=gray!7] (-0.15,0.55) -- (0.75,2.45) -- (2.85,2.55) -- (3.65,1.40) -- (2.75,-0.20) -- (0.75,-0.25) -- cycle;
  \coordinate (a) at (0.75,2.45);
  \coordinate (b) at (0.75,-0.25);
  \coordinate (q1) at (0.111,1.10);
  \coordinate (q2) at (3.481,1.10);
  \coordinate (p) at (1.35,1.10);
  \fill[teal!14, opacity=0.7] (a) -- (2.85,2.55) -- (3.65,1.40) -- (2.75,-0.20) -- (b) -- (p) -- cycle;
  \draw[thin, dotted, gray] (a) -- (b);
  \draw[thick, teal!70!black] (a) -- (p) -- (b);
  \draw[thick, dashed, blue!70!black] (q1) -- (q2);
  \fill (a) circle (2.2pt) node[above left] {\footnotesize $a$};
  \fill (b) circle (2.2pt) node[below left] {\footnotesize $b$};
  \fill[teal!70!black] (p) circle (2.2pt) node[below right, xshift=-2pt, yshift=-1pt] {\footnotesize $p$};
  \fill[blue!70!black] (q1) circle (2pt) node[left] {\footnotesize $q_1$};
  \fill[blue!70!black] (q2) circle (2pt) node[right] {\footnotesize $q_2$};
  \node[font=\footnotesize, teal!60!black] at (2.28,1.82) {$R_2(a,b,p)$};
  \node[font=\footnotesize, blue!70!black] at (2.68,0.78) {$b(a,b)$};
  \node[font=\footnotesize] at (1.75,-1.05) {(b) Region $R_2(a,b,p)$};
\end{scope}

\begin{scope}[shift={(13.5,0)}]
  \draw[thick, fill=gray!7] (-0.15,0.55) -- (0.75,2.45) -- (2.85,2.55) -- (3.65,1.40) -- (2.75,-0.20) -- (0.75,-0.25) -- cycle;
  \coordinate (w) at (-0.15,0.55);
  \coordinate (a) at (0.75,2.45);
  \coordinate (b) at (0.75,-0.25);
  \coordinate (vp) at (2.85,2.55);
  \coordinate (q1) at (0.111,1.10);
  \coordinate (q2) at (3.481,1.10);
  \coordinate (p) at (1.144,1.10);
  \coordinate (pp) at (1.867,1.10);
  \draw[very thick, blue!75!black] (q1) -- (pp);
  \draw[very thick, red!75!black, ->] (pp) -- (q2);
  \draw[thin, gray] (a) -- (p) -- (b);
  \draw[thin, gray, densely dotted] (w) -- (p);
  \draw[thick, red!75!black] (a) -- (pp) -- (b);
  \draw[thick, red!75!black] (vp) -- (pp);
  \fill (a) circle (2.2pt) node[above left] {\footnotesize $a$};
  \fill (b) circle (2.2pt) node[left, xshift=-1pt, yshift=2pt] {\footnotesize $b$};
  \fill (vp) circle (2.2pt) node[above right] {\footnotesize $v'$};
  \fill (w) circle (2.2pt) node[left] {\footnotesize $w$};
  \draw[fill=white, draw=blue!75!black, thick] ($(q1)+(-2.2pt,-2.2pt)$) rectangle ($(q1)+(2.2pt,2.2pt)$);
  \node[font=\footnotesize, blue!75!black, left] at ($(q1)+(-2pt,2pt)$) {$q_1$};
  \draw[fill=white, draw=blue!75!black, thick] ($(p)+(-2.2pt,-2.2pt)$) rectangle ($(p)+(2.2pt,2.2pt)$);
  \node[font=\scriptsize, blue!75!black] at (1.30,0.80) {$p$};
  \fill[red!75!black] (pp) circle (2.5pt);
  \node[font=\footnotesize, red!75!black] at (1.88,1.52) {$p'$};
  \fill[red!75!black] (q2) circle (2pt) node[right] {\footnotesize $q_2$};
  \node[font=\footnotesize, blue!75!black] at (-0.72,2.08) {$g_{v'}>0$};
  \draw[->, thin, blue!75!black] (-0.22,1.84) -- (0.58,1.18);
  \node[font=\footnotesize, red!75!black] at (3.92,0.15) {$g_{v'}<0$};
  \draw[->, thin, red!75!black] (3.42,0.36) -- (2.72,1.02);
  \node[font=\scriptsize, black!80] at (1.75,-0.66) {$\square$\,query \quad $\bullet$\,split};
  \node[font=\footnotesize] at (1.75,-1.05) {(c) Sign-change on $b(a,b)$};
\end{scope}
\end{tikzpicture}
\caption{Exact Euclidean-scale overview on convex polygons (nonconvex case in Figure~\ref{fig:nonconvex}). (a)~First clockwise exit $p' = F_2[u,v']$ from $\Vor(U^*)[u]$ splits $P$ into $R_u$, $A = R_L(v',p')$, $B = R_2(v',u,p')$. (b)~Region $R_2(a,b,p)$ and bisector $b(a,b)$. (c)~By Theorem~\ref{thm:sign}, $g_{v'}(x) = d(v',x) - d(a,x)$ is positive on $[q_1,p')$ and negative on $(p',q_2]$ around split $p' = F_3[a,b,v']$ ($\bullet$); query events ($\square$) come from $q_1$ and $w \in \partial P^\circ(b,a)$.}
\label{fig:overview}
\end{figure}
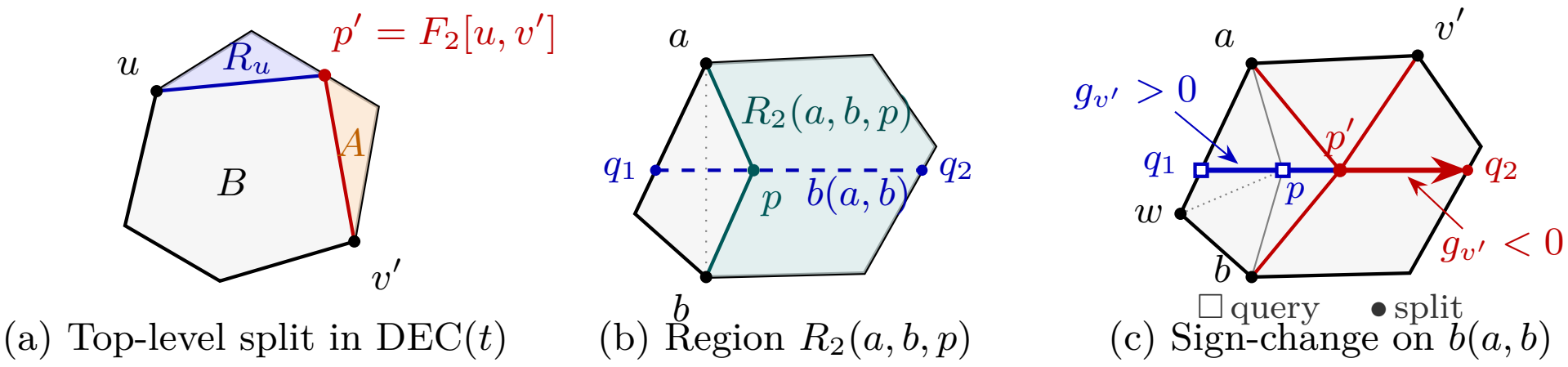

\subparagraph*{Closed Regions via Exterior Collar.}
Even under strict general position, a shortest path can coincide with $\partial P$ (e.g., on triangle $(0,0),(0,4),(6,1)$, $\pi((0,0),(0,2)) = \partial P(a,p)$ has zero area), touch reflex vertices on $\partial P^\circ(y,x)$, or share prefixes with another arm. For $x \neq y \in \partial P$ and a simple polygonal curve $\sigma \subset P$ from $x$ to $y$, form $\Gamma := \partial P(x,y) \circ \overline{\sigma}$ and define $R(\sigma; x, y) := \{q \in \operatorname{int}(P) \setminus \sigma : W(\Gamma, q) \neq 0\} \cup \partial P(x,y) \cup \sigma$, where $W(\Gamma, q)$ is the winding number of $\Gamma$ around $q$. Glue an exterior collar $\partial P \times [0,1]$ onto $P$ along $\partial P \equiv \partial P \times \{0\}$, forming a closed disk $\widetilde{P}$ with outer boundary $\partial \widetilde{P} = \partial P \times \{1\}$. Writing $\tilde{z} := (z,1)$ and $z\tilde{z} := \{z\}\times[0,1]$, extend $\sigma$ to the spanning arc $\widetilde{\sigma} := \tilde{x}x \cup \sigma \cup y\tilde{y}$ meeting $\partial\widetilde{P}$ only at $\{\tilde{x},\tilde{y}\}$. By the Jordan curve theorem, $\widetilde{\sigma}$ splits $\operatorname{int}(\widetilde{P})\setminus\widetilde{\sigma}$ into disjoint open disks $U_{\mathrm{in}}(\sigma)$ (bounded by $\widetilde{\Gamma} := \partial\widetilde{P}(\tilde{x},\tilde{y})\circ\overline{\widetilde{\sigma}}$, containing $\partial P^\circ(x,y)\times(0,1)$) and $U_{\mathrm{out}}(\sigma)$ (containing $\partial P^\circ(y,x)\times(0,1)$).

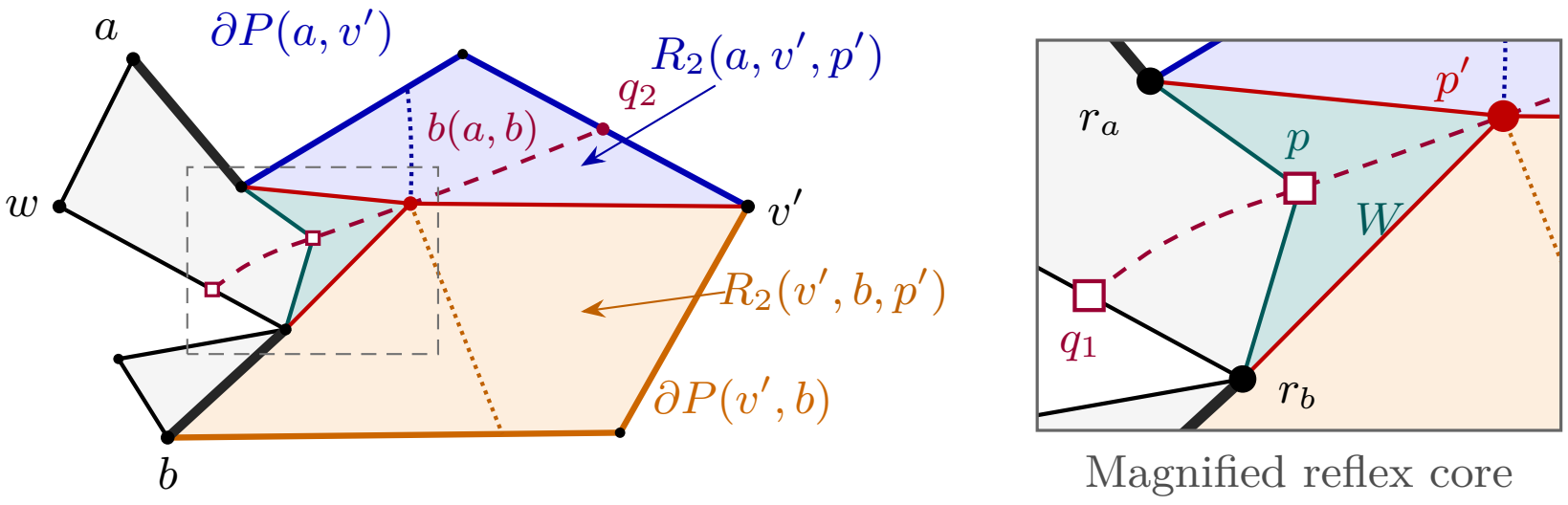
\begin{figure}[t]
\centering
\begin{tikzpicture}[>=Stealth]
\begin{scope}[scale=0.68]
  \coordinate (a)  at (0.00, 3.85);
  \coordinate (ra) at (1.10, 2.55);
  \coordinate (v2) at (3.35, 3.90);
  \coordinate (vp) at (6.25, 2.35);
  \coordinate (v4) at (4.95, 0.05);
  \coordinate (b)  at (0.35, 0.00);
  \coordinate (uL) at (-0.15, 0.80);
  \coordinate (rb) at (1.55, 1.10);
  \coordinate (w)  at (-0.75, 2.35);
  \coordinate (q1) at (0.803, 1.506);
  \coordinate (q2) at (4.776, 3.138);
  \coordinate (p)  at (1.828, 2.029);
  \coordinate (pp) at (2.819, 2.380);

  \fill[gray!8] (a) -- (ra) -- (v2) -- (vp) -- (v4) -- (b) -- (uL) -- (rb) -- (w) -- cycle;
  \fill[blue!11, opacity=0.85] (ra) -- (v2) -- (vp) -- (pp) -- cycle;
  \fill[orange!14, opacity=0.85] (pp) -- (vp) -- (v4) -- (b) -- (rb) -- cycle;
  \fill[teal!22, opacity=0.85] (ra) -- (pp) -- (rb) -- (p) -- cycle;

  \draw[thick] (a) -- (ra) -- (v2) -- (vp) -- (v4) -- (b) -- (uL) -- (rb) -- (w) -- cycle;
  \draw[very thick, blue!70!black] (a) -- (ra) -- (v2) -- (vp);
  \draw[very thick, orange!80!black] (vp) -- (v4) -- (b);

  \draw[densely dotted, thick, blue!60!black]
    plot[smooth] coordinates {(2.819,2.380) (2.829,2.676) (2.826,2.971) (2.812,3.266) (2.786,3.562)};
  \draw[densely dotted, thick, orange!75!black]
    plot[smooth] coordinates {(2.819,2.380) (3.053,1.794) (3.287,1.209) (3.520,0.623) (3.753,0.037)};
  \draw[thick, dashed, purple!80!black]
    plot[smooth] coordinates {(0.803,1.506) (1.121,1.735) (1.439,1.893) (1.757,2.005) (2.074,2.115) (2.392,2.227) (2.710,2.341) (3.028,2.455) (3.345,2.573) (3.663,2.694) (3.981,2.818) (4.299,2.945) (4.776,3.138)};

  \draw[line width=1.9pt, black!85] (a) -- (ra);
  \draw[line width=1.9pt, black!85] (b) -- (rb);
  \draw[thick, teal!70!black] (ra) -- (p) -- (rb);
  \draw[thick, red!75!black] (ra) -- (pp) -- (rb);
  \draw[thick, red!75!black] (vp) -- (pp);
  \draw[densely dashed, black!55, thin] (0.55,0.85) rectangle (3.10,2.75);

  \fill (a) circle (2.0pt) node[above left, xshift=1pt] {\footnotesize $a$};
  \fill (ra) circle (1.7pt); \fill (v2) circle (1.5pt);
  \fill (vp) circle (2.0pt) node[right] {\footnotesize $v'$};
  \fill (v4) circle (1.5pt);
  \fill (b) circle (2.0pt) node[below] {\footnotesize $b$};
  \fill (uL) circle (1.5pt); \fill (rb) circle (1.7pt);
  \fill (w) circle (2.0pt) node[left] {\footnotesize $w$};
  \draw[fill=white, draw=purple!80!black, semithick] ($(q1)+(-1.8pt,-1.8pt)$) rectangle ($(q1)+(1.8pt,1.8pt)$);
  \draw[fill=white, draw=purple!80!black, semithick] ($(p)+(-1.8pt,-1.8pt)$) rectangle ($(p)+(1.8pt,1.8pt)$);
  \fill[red!75!black] (pp) circle (2.1pt);
  \fill[purple!80!black] (q2) circle (1.9pt) node[above right, xshift=-1pt] {\footnotesize $q_2$};

  \node[font=\footnotesize, blue!65!black] at (6.45,3.88) {$R_2(a,v',p')$};
  \draw[->, thin, blue!65!black] (5.92,3.58) -- (4.55,2.76);
  \node[font=\footnotesize, orange!75!black] at (7.12,1.48) {$R_2(v',b,p')$};
  \draw[->, thin, orange!75!black] (6.02,1.48) -- (4.55,1.28);
  \node[font=\scriptsize, purple!80!black] at (3.56,3.12) {$b(a,b)$};
  \node[font=\footnotesize, blue!70!black] at (1.72,4.12) {$\partial P(a,v')$};
  \node[font=\footnotesize, orange!80!black] at (6.20,0.38) {$\partial P(v',b)$};
\end{scope}

\begin{scope}[xshift=6.25cm, yshift=0.05cm]
  \begin{scope}[scale=1.42, shift={(-0.55,-0.85)}]
    \clip (0.55,0.85) rectangle (3.10,2.75);
    \coordinate (a)  at (0.00, 3.85); \coordinate (ra) at (1.10, 2.55);
    \coordinate (v2) at (3.35, 3.90); \coordinate (vp) at (6.25, 2.35);
    \coordinate (v4) at (4.95, 0.05); \coordinate (b)  at (0.35, 0.00);
    \coordinate (uL) at (-0.15, 0.80); \coordinate (rb) at (1.55, 1.10);
    \coordinate (w)  at (-0.75, 2.35); \coordinate (q1) at (0.803, 1.506);
    \coordinate (q2) at (4.776, 3.138); \coordinate (p)  at (1.828, 2.029);
    \coordinate (pp) at (2.819, 2.380);

    \fill[gray!8] (a) -- (ra) -- (v2) -- (vp) -- (v4) -- (b) -- (uL) -- (rb) -- (w) -- cycle;
    \fill[blue!11, opacity=0.85] (ra) -- (v2) -- (vp) -- (pp) -- cycle;
    \fill[orange!14, opacity=0.85] (pp) -- (vp) -- (v4) -- (b) -- (rb) -- cycle;
    \fill[teal!22, opacity=0.85] (ra) -- (pp) -- (rb) -- (p) -- cycle;

    \draw[thick] (a) -- (ra) -- (v2) -- (vp) -- (v4) -- (b) -- (uL) -- (rb) -- (w) -- cycle;
    \draw[very thick, blue!70!black] (a) -- (ra) -- (v2) -- (vp);
    \draw[densely dotted, thick, blue!60!black]
      plot[smooth] coordinates {(2.819,2.380) (2.829,2.676) (2.826,2.971)};
    \draw[densely dotted, thick, orange!75!black]
      plot[smooth] coordinates {(2.819,2.380) (3.053,1.794) (3.287,1.209)};
    \draw[thick, dashed, purple!80!black]
      plot[smooth] coordinates {(0.803,1.506) (1.121,1.735) (1.439,1.893) (1.757,2.005) (2.074,2.115) (2.392,2.227) (2.710,2.341) (3.028,2.455) (3.345,2.573)};

    \draw[line width=2.2pt, black!85] (a) -- (ra);
    \draw[line width=2.2pt, black!85] (b) -- (rb);
    \draw[thick, teal!70!black] (ra) -- (p) -- (rb);
    \draw[thick, red!75!black] (ra) -- (pp) -- (rb);
    \draw[thick, red!75!black] (vp) -- (pp);

    \fill (ra) circle (1.9pt); \fill (rb) circle (1.9pt);
    \draw[fill=white, draw=purple!80!black, thick] ($(q1)+(-2pt,-2pt)$) rectangle ($(q1)+(2pt,2pt)$);
    \draw[fill=white, draw=purple!80!black, thick] ($(p)+(-2pt,-2pt)$) rectangle ($(p)+(2pt,2pt)$);
    \fill[red!75!black] (pp) circle (2.2pt);

    \node[font=\footnotesize] at (0.86,2.35) {$r_a$};
    \node[font=\footnotesize] at (1.82,1.02) {$r_b$};
    \node[font=\footnotesize, purple!80!black] at (0.76,1.26) {$q_1$};
    \node[font=\footnotesize, teal!75!black] at (1.82,2.24) {$p$};
    \node[font=\footnotesize, red!75!black] at (2.58,2.56) {$p'$};
    \node[font=\footnotesize, teal!70!black] at (2.22,1.88) {$W$};
  \end{scope}
  \draw[black!60, semithick] (0,0) rectangle (3.621,2.698);
  \node[font=\footnotesize, black!70, below] at (1.810,-0.04) {Magnified reflex core};
\end{scope}
\end{tikzpicture}
\caption{A $9$-vertex nonconvex polygon (left) and reflex-core inset (right) illustrating Lemma~\ref{lem:nest}. Arms share boundary prefix $\overline{a r_a}$ and reflex prefix $\overline{b r_b}$ ($r_b \in \partial P^\circ(b,a)$). Advancing from $p = F_3[a,b,w]$ ($\square$) to $p' = F_3[a,b,v']$ ($\bullet$) nests $R_2(a,b,p') \subseteq R_2(a,b,p)$ with open residual $W$, and $\pi(v',p')$ splits $R_2(a,b,p')$ into $R_2(a,v',p')$ and $R_2(v',b,p')$ (dotted child bisectors).}
\label{fig:nonconvex}
\end{figure}

For $|N| \in \{1,2\}$ and $x,y \in N \cup \{p\}$, put $\mathcal{R}(N,p,(x,y)) := R(\sigma;x,y)$ with $\sigma = \pi(a,p)$ for $R_R(a,p) := \mathcal{R}(\{a\},p,(a,p))$, $\sigma = \pi(p,b)$ for $R_L(b,p) := \mathcal{R}(\{b\},p,(p,b))$, and $\sigma = C(p) := \pi(a,p) \cup \pi(b,p)$ for $R_2(a,b,p) := \mathcal{R}(\{a,b\},p,(a,b))$ (Figures~\ref{fig:overview}(b) and~\ref{fig:nonconvex}). Orient $b(a,b)$ from $q_1 = q_1(a,b) := F_2[b,a]$ to $q_2 = q_2(a,b) := F_2[a,b]$ (omitting arguments when $(a,b)$ is clear from context) with strictly increasing parametrization $\pos_{a,b}: b(a,b) \to [0,1]$.

\begin{lemma}[Separator, Barrier, and Nesting Lemma]\label{lem:nest}
\leavevmode
\begin{enumerate}[1.]
  \item \emph{(Closedness and barrier)} For any simple polygonal separator $\sigma \subset P$ from $x$ to $y$ ($x \neq y \in \partial P$), $R(\sigma;x,y) = \overline{U_{\mathrm{in}}(\sigma)} \cap P$ is compact with $\partial R(\sigma;x,y) \subseteq \partial P(x,y) \cup \sigma$. Every curve in $P$ from $s \in \partial P^\circ(y,x)$ to $q \in R(\sigma;x,y)$ hits $\sigma$.
  \item \emph{(Cut ordering and nesting)} Under strict general position, for $a \neq b \in V$ and $x \in b(a,b)$, $C(x) = \pi(a,x) \cup \pi(b,x)$ is simple and meets $b(a,b)$ only at $x$, with $d(a,\cdot) < d(b,\cdot)$ on $\pi(a,x)\setminus\{x\}$ and $d(b,\cdot) < d(a,\cdot)$ on $\pi(b,x)\setminus\{x\}$. Thus $b(a,b) \cap R_2(a,b,x) = b(a,b)[x,q_2]$, and $\pos_{a,b}(x) \le \pos_{a,b}(y)$ gives $U_{\mathrm{in}}(C(y)) \subseteq U_{\mathrm{in}}(C(x))$ and $R_2(a,b,y) \subseteq R_2(a,b,x)$.
  \item \emph{(Child partitions and residual closures)} Under strict general position:
  (a)~\emph{Two-site split:} for $v' \in V \cap \partial P^\circ(a,b)$ with $p'=F_3[a,b,v']$ and $\pos_{a,b}(p) \le \pos_{a,b}(p')$, $R_2(a,b,p') = R_2(a,v',p') \cup R_2(v',b,p') \subseteq R_2(a,b,p)$;
  (b)~\emph{Base split:} for $q_2 = F_2[a,b]$, $R_2(a,b,q_2) = R_R(a,q_2) \cup R_L(b,q_2) \subseteq R_2(a,b,p)$;
  (c)~\emph{Single-site splits:} for $R_R(a,p)$ ($p = F_2[a,c]$), $v' \in V \cap \partial P^\circ(a,p)$, $p' = F_2[v',a] \in \partial P^\circ(v',p)$, $R_R(a,p') = R_2(a,v',p') \cup R_R(v',p') \subseteq R_R(a,p)$ (symmetrically $R_L(b,p') = R_L(v',p') \cup R_2(v',b,p') \subseteq R_L(b,p)$ for $p=F_2[c,b]$, $v' \in V \cap \partial P^\circ(p,b)$, $p'=F_2[b,v'] \in \partial P^\circ(p,v')$);
  (d)~\emph{Top-level partition:} for $u \neq v' \in V$ and $p' = F_2[u,v']$, $P = R_R(u,p') \cup R_L(v',p') \cup R_2(v',u,p')$;
  (e)~\emph{Residuals:} in each split~(a)--(c) with parent $R = \overline{U_{\mathrm{in}}(R)}\cap P$ and child union $A \cup B = R' = \overline{U_{\mathrm{in}}(R')}\cap P \subseteq R$, the open residual $W := (U_{\mathrm{in}}(R) \setminus \overline{U_{\mathrm{in}}(R')}) \cap \operatorname{int}(P)$ satisfies $\partial\overline{W} \subseteq \partial W \subseteq \Sigma_{\mathrm{res}}$ and $R \setminus (A \cup B) \subseteq W \cup \Sigma_{\mathrm{res}}$, where $\Sigma_{\mathrm{res}}$ is $C(p)\cup C(p')$ in~(a), $C(p)\cup C(q_2)$ in~(b), $\pi(a,p)\cup\pi(a,p')\cup\partial P(p',p)$ in~(c, right), and $\pi(b,p)\cup\pi(b,p')\cup\partial P(p,p')$ in~(c, left).
\end{enumerate}
\end{lemma}
\begin{proof}
\emph{Part~(1).} Radially retracting $\partial\widetilde{P}(\tilde{x},\tilde{y})$ to $\partial P(x,y)$ misses $\operatorname{int}(P)\setminus\sigma$, so $W(\Gamma,q) = W(\widetilde{\Gamma},q) \in \{-1,0\}$ equals $-1$ on $U_{\mathrm{in}}(\sigma)\cap\operatorname{int}(P)$ and $0$ on $U_{\mathrm{out}}(\sigma)\cap\operatorname{int}(P)$. Any $z \in \partial P^\circ(x,y)\setminus\sigma$ (resp.\ $\partial P^\circ(y,x)\setminus\sigma$) has a neighborhood in $\operatorname{int}(\widetilde{P})\setminus\widetilde{\sigma}$ meeting $\partial P^\circ(x,y)\times(0,1)$ (resp.\ $\partial P^\circ(y,x)\times(0,1)$), so $z \in U_{\mathrm{in}}(\sigma)$ (resp.\ $U_{\mathrm{out}}(\sigma)$). Since $\sigma \subset \partial U_{\mathrm{in}}(\sigma)$, $R(\sigma;x,y) = \overline{U_{\mathrm{in}}(\sigma)} \cap P$ is compact with $\partial R \subseteq \partial P(x,y)\cup\sigma$. Any curve in $P$ from $s \in \partial P^\circ(y,x)$ to $q \in R$ either starts or ends on $\sigma$, or joins $U_{\mathrm{out}}(\sigma)$ to $U_{\mathrm{in}}(\sigma)$ inside $\operatorname{int}(\widetilde{P})$ and therefore hits $\widetilde{\sigma}\cap P = \sigma$.

\emph{Part~(2).} If $\pi(a,x)$ met $b(a,b)$ at $z \neq x$, then $d(b,x) \le d(b,z)+d(z,x) = d(a,x) = d(b,x)$; by shortest-path uniqueness, $\pi(a,x)$ and $\pi(b,x)$ share $\pi(z,x)$, so their first meeting point $r \neq x$ is a reflex vertex with $d(a,r)=d(b,r)$ (as $r \notin \{a,b\}$ since $d(a,x)=d(b,x)$), contradicting strict general position~(1). Symmetrically $\pi(b,x)\setminus\{x\}$ misses $b(a,b)$. Hence $C(x)$ is simple, meets $b(a,b)$ only at $x$, and has strict owners away from $x$. Consequently $b(a,b)\setminus\{x\}$ misses $\widetilde{C}(x)$, giving $b(a,b)[q_1,x) \subset U_{\mathrm{out}}(C(x))$, $b(a,b)(x,q_2] \subset U_{\mathrm{in}}(C(x))$, and $b(a,b) \cap R_2(a,b,x) = b(a,b)[x,q_2]$. For $\pos_{a,b}(x) < \pos_{a,b}(y)$, strict ownership yields $\pi(a,y)\cap\pi(b,x)=\emptyset=\pi(b,y)\cap\pi(a,x)$, while shortest-path uniqueness makes $\pi(a,x)\cap\pi(a,y)=\pi(a,r_a)$ and $\pi(b,x)\cap\pi(b,y)=\pi(b,r_b)$ common prefixes. The trimmed suffixes miss $\widetilde{C}(x)$ and reach $y \in U_{\mathrm{in}}(C(x))$, so $\widetilde{C}(y) \subseteq \overline{U_{\mathrm{in}}(C(x))}$; symmetrically $\widetilde{C}(x) \subseteq \overline{U_{\mathrm{out}}(C(y))}$. Because $U_{\mathrm{in}}(C(y))$ is connected, misses $\widetilde{C}(x)$, and meets $\partial P^\circ(a,b)\times(0,1) \subset U_{\mathrm{in}}(C(x))$, we obtain $U_{\mathrm{in}}(C(y)) \subseteq U_{\mathrm{in}}(C(x))$ and $R_2(a,b,y) \subseteq R_2(a,b,x)$.

\emph{Part~(3).}
In~(a), strict general position~(1) forces $\pi(a,p'),\pi(b,p'),\pi(v',p')$ to meet only at $p'$ ($v' \notin C(p')$ by the triangle inequality), so $\tilde{v}'v'\cup\pi(v',p')$ spans $\overline{U_{\mathrm{in}}(C(p'))}$ and splits $R_2(a,b,p') = A \cup B \subseteq R_2(a,b,p)$.
In~(b), $\tilde{q}_2 q_2$ spans $\overline{U_{\mathrm{in}}(C(q_2))}$, splitting $R_2(a,b,q_2) = R_R(a,q_2)\cup R_L(b,q_2)$.
In~(c, right), writing $\pi(a,p)\cap\pi(a,p')=\pi(a,r_a)$ ($r_a \in \{p,p'\}$ allowed), $\widetilde{\pi}(a,p')\setminus\widetilde{\pi}(a,p)$ contains $(p',\tfrac{1}{2}) \in U_{\mathrm{in}}(\pi(a,p))$ while $\widetilde{\pi}(a,p)\setminus\widetilde{\pi}(a,p')$ contains $(p,\tfrac{1}{2}) \in U_{\mathrm{out}}(\pi(a,p'))$, giving $R_R(a,p') \subseteq R_R(a,p)$; then $\tilde{v}'v'\cup\pi(v',p')$ spans $\overline{U_{\mathrm{in}}(\pi(a,p'))}$ to split $R_R(a,p') = R_2(a,v',p') \cup R_R(v',p')$ (left symmetric).
In~(d), $\widetilde{\pi}(u,p')\cup\widetilde{\pi}(v',p')\cup p'\tilde{p}'$ forms a $3$-star partitioning $\widetilde{P}$ into the three child disks.
In~(e), $W = U_{\mathrm{in}}(R) \cap (\mathbb{R}^2\setminus\overline{U_{\mathrm{in}}(R')}) \cap \operatorname{int}(P)$ gives $\partial\overline{W} \subseteq \partial W \subseteq \sigma_R\cup\sigma_{R'}\cup(\partial P(x_R,y_R)\setminus\partial P^\circ(x_{R'},y_{R'})) = \Sigma_{\mathrm{res}}$ (since $\partial P^\circ(y_R,x_R)\setminus\sigma_R \subset U_{\mathrm{out}}(R)$ and $\partial P^\circ(x_{R'},y_{R'})\setminus\sigma_{R'} \subset U_{\mathrm{in}}(R')$), and $R \setminus R' \subseteq W \cup \Sigma_{\mathrm{res}}$.
\end{proof}

\subparagraph*{Local Solutions, Isolation, and DP States.}
Given a region $R = \mathcal{R}(N,p,(x,y))$ and threshold $t \ge 0$, an \emph{admissible local solution} is $S \subseteq V$ satisfying: (1)~$N \subseteq S \subseteq V \cap \partial P(x,y)$; (2)~each $u \in N$ is weakly nearest at $p$ among $S$; and (3)~$\max_{q \in R} d(S,q) \le t$. \emph{Isolation:} if $U \subseteq V$ burns $R$ in time $t$ with each $u \in N$ weakly nearest at $p$, then $S := U \cap \partial P(x,y)$ is admissible: for $s \in U \setminus S \subseteq \partial P^\circ(y,x)$ and $q \in R$, Lemma~\ref{lem:nest}(1) forces $\pi(s,q)$ to cross some $\pi(u,p)$ at $z$, giving $d(s,q) = d(s,z)+d(z,q) \ge d(u,z)+d(z,q) \ge d(u,q) \ge d(S,q)$. Counting legal sites by closed boundary arcs $V \cap \partial P(x,y)$ ensures child domains overlap only in $\{v'\}$ (or $\emptyset$ at $q_2$), even when geometric closures share outside reflex vertices like $r_b$ in Figure~\ref{fig:nonconvex}. Our DP stores minimum admissible $|S|$ ($\min\emptyset=\infty$) in $\DP_R[a][c]$ for $R_R(a,F_2[a,c])$, $\DP_L[b][c]$ for $R_L(b,F_2[c,b])$ ($O(n^2)$ each), and $\DP_2[a][b][w]$ (also written $\DP_2(a,b,p)$) for $R_2(a,b,p)$ with $p \in \{q_1\}\cup\{F_3[a,b,w] : w \in V \cap \partial P^\circ(b,a)\}$, using index sentinel $\mathsf{Q1}$ for $p = q_1$ ($O(n^3)$ states).

\section{Coverage Queries, Candidate Radii, and \texorpdfstring{$\DEC(t)$}{DEC(t)}}\label{sec:dec}

\begin{lemma}[Interior Maxima, RMQ Coverage, and Candidate Radii]\label{lem:rmq}
Let $P$ be any simple polygon (no general position is assumed in parts~(1)--(2)).
\begin{enumerate}[1.]
  \item \emph{(Interior-maximum exclusion)} For nonempty compact $K \subseteq P$ and $N \subseteq V$ ($|N| \in \{1,2\}$), $q \mapsto d(N,q)$ attains its maximum over $K$ on $\partial K$; in particular, $\max_{q \in P} d(u,q) = \max_{w \in V} d(u,w)$ for every $u \in V$.
  \item \emph{(Boundary monotonicity and $O(1)$ RMQs)} For distinct $a,b \in V$, $h(x) := d(a,x) - d(b,x)$ is nondecreasing on $\partial P(a,b)$ with a nonempty zero set (point or closed interval) in $\partial P^\circ(a,b)$. After $O(n^2)$ preprocessing time and space ($O(n^2\log n)$ using only~\cite{GH89}) building $n$ 1D RMQ structures, given $u \in V$, $x,y \in \partial P$ with edge locations and $d(u,x), d(u,y)$, and $t \ge 0$, testing whether $u$ burns $\partial P(x,y)$ takes $O(1)$ time. Thus whenever $\sigma$ is a simple separator (always for $|N|=1$, and for $N=\{a,b\}$ under strict general position by Lemma~\ref{lem:nest}(2)), given $d(u,p)$ for $u \in N$ (and, for $N=\{a,b\}$, $p \in b(a,b)$ and any zero $q_2$ of $h$ on $\partial P(a,b)$ with $d(a,q_2)$), testing whether $N$ burns $\mathcal{R}(N,p,(x,y))$ takes $O(1)$ time.
  \item \emph{(Candidate radius records)} Under strict general position, for every nonempty $U \subseteq V$, $\max_{q \in P} d(U,q)$ is attained by a record in $\mathcal{F} = \mathcal{F}_1 \cup \mathcal{F}_2 \cup \mathcal{F}_3$ ($|\mathcal{F}| = O(n^3)$) storing sites, point, and radius: $\mathcal{F}_1 = \{((u,w),w,d(u,w)) : u,w \in V\}$, $\mathcal{F}_2 = \{((a,b),\allowbreak F_2[a,b],d(a,F_2[a,b])) : a \neq b \in V\}$, and $\mathcal{F}_3 = \{((a,b,c),p,d(a,p)) : p = F_3[a,b,c]\text{ exists}\}$.
\end{enumerate}
\end{lemma}
\begin{proof}
(1)~For $x \in \operatorname{int}(K) \subseteq \operatorname{int}(P)$ and $u \in N$, unique $\pi(u,x)$ ends at a visible anchor $r_u$ with unit direction $\hat{e}_u = (x-r_u)/\|x-r_u\|$. Near $x$, finitely many visible anchors $r$ give branches $c_r + \|y-r\|$; by continuity, closedness of visibility, and uniqueness of $\pi(u,x)$, all anchors active along sequences $y_m \to x$ share $\hat{e}_u$. Choosing unit $\hat{v}$ with $\hat{v}\cdot\hat{e}_u \ge 0$ for all $u \in N$ ($\hat{v}=\hat{e}_u$ if $|N|=1$; $\hat{v}\parallel \hat{e}_a+\hat{e}_b$, or $\hat{v}\perp \hat{e}_a$ if $\hat{e}_a=-\hat{e}_b$), small $\delta > 0$ with $x+\delta\hat{v} \in \operatorname{int}(K)$ gives $\|x+\delta\hat{v}-r\|^2 = \|x-r\|^2 + 2\delta\|x-r\|(\hat{v}\cdot\hat{e}_u) + \delta^2 > \|x-r\|^2$ on every active branch while inactive anchors have a positive gap, so $d(N,x+\delta\hat{v}) > d(N,x)$. Edge convexity~\cite{PSR89,Aro89} yields $\max_{q\in P} d(u,q) = \max_{w\in V} d(u,w)$.

(2)~For clockwise $a,x,y,b$ on $\partial P$, alternating geodesics $\pi(a,y),\pi(b,x)$ meet at $z$; splicing gives $d(a,x)+d(b,y) \le d(a,y)+d(b,x)$, so $h(x) \le h(y)$. Since $h(a) < 0 < h(b)$, any zero $q_2 \in \partial P^\circ(a,b)$ makes $a$ weakly nearest on $\partial P(a,q_2)$ and $b$ on $\partial P(q_2,b)$. Computing shortest-path trees $T(u)$ in $O(n^2)$ total time~\cite{GHLST87} (or $O(n^2\log n)$ via~\cite{GH89}) and building $n$ 1D RMQs~\cite{BFC00} on length-$2n$ arrays $A_u[i] = d(u,v_{i \bmod n})$ ($\max\emptyset=-\infty$) takes $O(n^2)$ space and gives, by edge convexity, $\max_{q\in\partial P(x,y)} d(u,q) = \max\{d(u,x), d(u,y), \max_{w\in V\cap\partial P^\circ(x,y)} d(u,w)\}$. Same-edge $x \neq y$ separate into the short subsegment (empty interior) vs.\ wrap-around arc (querying all $n$ vertices remains exact even when $x$ or $y$ is a vertex, as $d(u,x),d(u,y)$ appear outside). For $R = \mathcal{R}(N,p,(x,y))$ with simple separator $\sigma$, Lemma~\ref{lem:nest}(1) and part~(1) place the maximum on $\partial P(x,y)\cup\sigma$, where $d(N,q) \le d(u,p)$ along $\pi(u,p)$, giving $O(1)$ evaluation via one RMQ ($|N|=1$) or two RMQs split at $q_2$ plus $\max(d(a,p),d(b,p))$ and $d(a,q_2)$ ($N=\{a,b\}$).

(3)~Let $q^* \in P$ maximize $d(U,\cdot)$ and $N = \{u \in U : d(u,q^*) = d(U,q^*)\}$. If $q^* \in \operatorname{int}(P)$, all $w \in U \setminus N$ have a positive gap, so $d(U,\cdot) = d(N,\cdot)$ on a small closed disk $K \subset \operatorname{int}(P)$ around $q^*$; part~(1) excludes $|N| \in \{1,2\}$ and strict general position~(3) forces $|N| = 3$ ($\mathcal{F}_3$). If $q^* \in \partial P$, let $e \subset \partial P$ be an edge containing $q^*$ and pick $u \in N$. For every $v \in U \setminus \{u\}$, part~(2) and strict general position imply that $e \cap \Vor(\{u,v\})[u]$ is a union of at most two closed subsegments of $e$ (split only at $e \cap \{F_2[u,v], F_2[v,u]\}$). Hence $e \cap \Vor(U)[u]$ is a finite union of closed subsegments, and the connected component $I = [z_1, z_2]$ containing $q^*$ satisfies $d(U,\cdot) = d(u,\cdot)$ throughout $I$. By edge convexity, $d(U,q^*) = \max_{x \in I} d(u,x)$ is attained at an endpoint $z \in \{z_1, z_2\}$ with $d(U,z) = d(u,z) = d(U,q^*)$. If $z$ is a vertex $w \in V$, then $((u,w), w, d(u,w)) \in \mathcal{F}_1$ attains $d(U,q^*)$. Otherwise $z \in \operatorname{int}(e)$ is a boundary point of $e \cap \Vor(U)[u]$ within $e$, so a sequence $x_m \in e \setminus \Vor(U)[u]$ converges to $z$; by finiteness of $U$, some $v \in U \setminus \{u\}$ satisfies $d(v,x_m) < d(u,x_m)$ infinitely often, and continuity gives $d(v,z) = d(u,z) = d(U,z)$, so $z \in \{F_2[u,v], F_2[v,u]\}$ gives an $\mathcal{F}_2$ record attaining $d(U,q^*)$.
\end{proof}

Set $\opt(t) := \min\{|U| : U \subseteq V,\ \max_{q \in P} d(U,q) \le t\}$ ($\min\emptyset = \infty$).

\begin{theorem}[Decoupled Decision Reduction]\label{thm:dec}
For any $t \ge 0$, $\opt(t) = 1$ if and only if $\min_{u \in V} \max_{w \in V} d(u,w) \le t$. Whenever $\opt(t) \ge 2$ (including $\infty$),
\begin{equation}\label{eq:top}
\begin{aligned}
  \opt(t) = \min\Bigl\{&\DP_L[v'][u] + \DP_2[v'][u][\mathsf{Q1}] - 1 :\\
  &u \neq v' \in V,\ p' = F_2[u,v'],\ d(u,p') \le t,\ \max_{w \in V \cap \partial P^\circ(u,p')} d(u,w) \le t\Bigr\}.
\end{aligned}
\end{equation}
Binary search over sorted radii of $\mathcal{F}$ finds the minimum $t^*$ with $\opt(t^*) \le k$ in $O(\log n)$ calls to $\DEC(t)$. Retaining the winning DP table (or rerunning $\DEC(t^*)$) reconstructs an optimal $U^*$ in $O(n)$ time via $4|U^*| - 4$ backpointer calls (Algorithm~\ref{alg:dec}, for $|U^*| \ge 2$), emitting each site once.
\end{theorem}
\begin{proof}
Case $\opt(t)=1$ is Lemma~\ref{lem:rmq}(1). If $2 \le |U^*| = \opt(t) < \infty$, pick $u \in U^*$. Walking clockwise from $u$, the first exit $p'$ from $\Vor(U^*)[u]$ (Figure~\ref{fig:overview}(a)) precedes the next site of $U^*$; by strict general position~(1)--(2), $p' = F_2[u,v'] = q_1(v',u) \notin V$ for unique $v' \in U^*\setminus\{u\}$, with $d(u,p') \le t$ and $\partial P(u,p') \subset \Vor(U^*)[u]$. By Lemma~\ref{lem:nest}(3d) and Isolation, $U^*$ restricts on $A = R_L(v',p')$ and $B = R_2(v',u,p')$ to admissible sets overlapping in $\{v'\}$, upper-bounding~\eqref{eq:top} by $|U^*|$. Conversely, any finite $(u,v')$ in~\eqref{eq:top} with admissible $S_A, S_B$ yields $U = S_A \cup S_B$ of size $\le |S_A| + |S_B| - 1$; Lemma~\ref{lem:rmq}(2) ensures $u \in S_B$ burns $R_u = R_R(u,p')$, so $U$ burns $P = R_u \cup A \cup B$ (Lemma~\ref{lem:nest}(3d)), handling $\opt(t)=\infty$ as well. Monotonicity of $\opt(t)$ and Lemma~\ref{lem:rmq}(3) give $O(\log n)$ binary-search calls. For $m = |U^*| \ge 2$, emitting $u,v'$ at the root leaves $m-2$ introducing splits (each adding one fresh vertex and one two-site call), yielding $1+(m-2)=m-1$ pair base splits and $1+2(m-1)=2m-1$ single-site leaves: $4m - 4$ constant-time calls total, emitting each site once without repeated set unions.
\end{proof}

\section{Bisector Sign-Change, Weighted-Scan ERA, and Convex Polygons}\label{sec:era}

\begin{theorem}[Bisector Sign-Change and Ordering]\label{thm:sign}
Let $a \neq b \in V$ in strict general position, $v' \in V \cap \partial P^\circ(a,b)$, and $g_{v'}(x) := d(v',x) - d(a,x)$ on $b(a,b)$ (Figure~\ref{fig:overview}(c)). Then:
(1)~$F_3[a,b,v']$ exists in $P$ iff $g_{v'}(q_1) > 0$ and $g_{v'}(q_2) < 0$;
(2)~when $p' = F_3[a,b,v']$ exists, it is the unique zero of $g_{v'}$ on $b(a,b)$, with $g_{v'} > 0$ on $[q_1, p')$ and $g_{v'} < 0$ on $(p', q_2]$;
(3)~when $F_3[a,b,v']$ exists, for every $p \in b(a,b)$, $d(v',p) \ge d(a,p) \iff \pos_{a,b}(p) \le \pos_{a,b}(F_3[a,b,v'])$.
\end{theorem}
\begin{proof}
\emph{Part~(1).} ($\Leftarrow$)~Immediate by continuity of $g_{v'}$ on $b(a,b)$. ($\Rightarrow$)~Suppose $p' = F_3[a,b,v']$ exists. If $g_{v'}(q_1) \le 0$, strict general position~(2) gives $g_{v'}(q_1) < 0$, so $v'$ is strictly nearest along $\pi(v',q_1)$, contradicting that $\pi(v',q_1)$ crosses $C(p') = \pi(a,p')\cup\pi(p',b)$ (alternating $a,v',b,q_1$). If $g_{v'}(q_2) \ge 0$, then $g_{v'}(q_2) > 0$, so $a,b$ strictly beat $v'$ along $\pi(a,q_2),\pi(b,q_2)$; however, $\pi(v',p') \cup b(a,b)[p',q_1]$ joins $v'$ to $q_1$ across $(a,b)$ and must hit $C(q_2)$ at some $x$, impossible on $\pi(v',p')$ ($v'$ weakly nearest) and on $b(a,b)[p',q_1]$ since $C(q_2)\cap b(a,b)=\{q_2\}$ (Lemma~\ref{lem:nest}(2)).

\emph{Part~(2) and~(3).} Suppose for contradiction that $g_{v'}$ has distinct zeros $p_1, p_2 \in b(a,b)$ with $\pos_{a,b}(p_1) < \pos_{a,b}(p_2)$ (in $\operatorname{int}(P)$ by strict general position~(2)). Then $\pi(v',p_1) \cup b(a,b)[p_1,q_1]$ joins $v' \in \partial P^\circ(a,b)$ to $q_1 \in \partial P^\circ(b,a)$ and hits $C(p_2)$ at some $x \in P$. Since $C(p_2) \cap b(a,b) = \{p_2\}$ (Lemma~\ref{lem:nest}(2)) and $\pos_{a,b}(p_1) < \pos_{a,b}(p_2)$, we have $x \in \pi(v',p_1) \setminus \{p_1\}$. Picking $u \in \{a,b\}$ with $x \in \pi(u,p_2)$, the burn path $\pi(u,p_2)$ in $\Vor(\{a,b,v'\})$ gives $d(u,x) \le d(v',x)$, whereas Lemma~\ref{lem:nest}(2) on $(v',u)$ at $p_1 \in b(v',u)$ gives $d(v',x) < d(u,x)$, a contradiction. Thus $p'$ is the unique zero of $g_{v'}$ on $b(a,b)$, continuity with part~(1) fixes $g_{v'} > 0$ on $[q_1,p')$ and $g_{v'} < 0$ on $(p',q_2]$, and part~(3) is immediate.
\end{proof}

\begin{corollary}[$O(\log n)$-Time Bisector Comparator]\label{cor:cmp}
Fix $(a,b)$ along $b(a,b)$ from $q_1 = F_2[b,a]$ to $q_2 = F_2[a,b]$. Sentinel $\bot$ ($-\infty$) precedes all points, $q_1$ ($\mathsf{Q1}$) precedes all Type~III points, and $q_2$ ($\mathsf{Q2}$) follows them; equal witnesses $w_1 = w_2$ compare equal in $O(1)$ time. For distinct $w_1 \neq w_2 \in V \setminus \{a,b\}$ with $p_1 = F_3[a,b,w_1]$ and $p_2 = F_3[a,b,w_2]$ (distinct by strict general position~(3)), deciding $\pos_{a,b}(p_1) < \pos_{a,b}(p_2)$ takes $O(\log n)$ time using cached $d(a,p_1)$ and one query~\cite{GH89} for $d(w_2,p_1)$: if $w_2 \in \partial P^\circ(a,b)$, then $\pos_{a,b}(p_1) < \pos_{a,b}(p_2) \iff d(w_2,p_1) > d(a,p_1)$ (Theorem~\ref{thm:sign}(2)); if $w_2 \in \partial P^\circ(b,a)$, then $\pos_{a,b}(p_1) < \pos_{a,b}(p_2) \iff d(w_2,p_1) < d(a,p_1)$ (Theorem~\ref{thm:sign}(2) on $(b,a)$). Caching the triangle containing $p_1$ upon creation (or locating it once in $O(\log n)$ time), sorting $L[a,b] := \{q_1\} \cup \{F_3[a,b,w] : w \in V \setminus \{a,b\}\}$ takes $O(n \log^2 n)$ time per pair and $O(n^3 \log^2 n)$ time total.
\end{corollary}

\subparagraph*{Weighted Backward Scan for ERA.}
By Theorem~\ref{thm:sign}(3), ERA's recurrence for $R_2(a,b,p)$ ($d(a,p) \le t$) becomes
\begin{equation}\label{eq:suf}
  \DP_2(a,b,p) = \min\Bigl\{\Base(a,b),\; \min_{v' \in \mathcal{C}_{a,b}(p,t)} \bigl(\DP_2[a][v'][b] + \DP_2[v'][b][a] - 1\bigr)\Bigr\},
\end{equation}
where $p' = F_3[a,b,v']$, $\Base(a,b) = \infty$ if $d(a,q_2) > t$ and $\DP_R[a][b] + \DP_L[b][a]$ otherwise, and $\mathcal{C}_{a,b}(p,t) = \{v' \in V \cap \partial P^\circ(a,b) : p'\text{ exists},\ \pos_{a,b}(p') \ge \pos_{a,b}(p),\ d(v',p') \le t\}$. Because $L[a,b]$ mixes query and split events and the affordability test $d(v',p') \le t$ need not be monotone along $b(a,b)$ (an earlier split can satisfy $\le t$ while a later split exceeds $t$), $\mathcal{C}_{a,b}(p,t)$ is a suffix of the \emph{filtered} affordable splits rather than of $L[a,b]$. Assigning every split $v' \in V \cap \partial P^\circ(a,b)$ weight $W_t(v') := \DP_2[a][v'][b] + \DP_2[v'][b][a] - 1$ if $d(v',p') \le t$ and $W_t(v') := \infty$ otherwise, one backward sweep of $L[a,b]$ maintains $\mathrm{suf} = \min\{\Base(a,b), \min\{W_t(v') : v'\text{ split at or after } p\}\}$, while query events read $\mathrm{suf}$ without modifying it (Algorithm~\ref{alg:dec}).

\begin{algorithm}[t]
\caption{Decision Routine $\DEC(t)$ via Weighted-Scan ERA}\label{alg:dec}
\footnotesize
\noindent\textbf{Input:} $t \ge 0$; RMQs (Lem.~\ref{lem:rmq}), $F_2, F_3$ (cached radii/edges/triangles), sorted lists $L[a,b]$ (Cor.~\ref{cor:cmp}).\\
\textbf{Output:} Minimum $|U|$ with $\max_{q \in P} d(U,q) \le t$ (or $\infty$), plus $O(1)$ backpointers per state.
\begin{enumerate}[1.]
  \item If $\min_{u \in V} \max_{w \in V} d(u,w) \le t$, \textbf{return} $1$. Initialize $\DP_R, \DP_L, \DP_2 \leftarrow \infty$.
  \item \textbf{for} level $\ell = 0, 1, \dots, n-2$ \textbf{do}
  \begin{enumerate}[(a)]
    \item \emph{Single-site ($\ell$):} For $R_R(a,p)$ ($p = F_2[a,c]$, $|V \cap \partial P^\circ(a,p)| = \ell$, $d(a,p) \le t$): if $a$ burns $R_R(a,p)$ (Lem.~\ref{lem:rmq}), set $\DP_R[a][c] \leftarrow 1$ with backpointer $\mathsf{LEAF}$; else minimize $\DP_R[v'][a] + \DP_2[a][v'][\mathsf{Q1}] - 1$ over $v' \in V \cap \partial P^\circ(a,p)$ with $p' = F_2[v',a] \in \partial P^\circ(v',p)$, $d(v',p') \le t$, and $\partial P(p',p)$ burned by $a$, storing the winning $v'$ as backpointer. Symmetrically compute $\DP_L[b][c]$ ($R_L(b,F_2[c,b])$) with $p' = F_2[b,v'] \in \partial P^\circ(p,v')$, $d(v',p') \le t$, and $\partial P(p,p')$ burned by $b$, recording $\mathsf{LEAF}$ or winning $v'$.
    \item \emph{Two-site ($\ell$):} For $(a,b)$ with $|V \cap \partial P^\circ(a,b)| = \ell$: set $\mathrm{suf} \leftarrow \Base(a,b)$ (backpointer $\mathsf{BASE}$) and scan $L[a,b]$ backward from $q_2$ to $q_1$: on split $v' \in V \cap \partial P^\circ(a,b)$, if $W_t(v') < \mathrm{suf}$, update $\mathrm{suf} \leftarrow W_t(v')$ and record backpointer $v'$; on query $p \in \{q_1\} \cup \{F_3[a,b,w] : w \in V \cap \partial P^\circ(b,a)\}$, if $d(a,p) \le t$, set $\DP_2(a,b,p) \leftarrow \mathrm{suf}$ with the current suffix backpointer (never modifying $\mathrm{suf}$).
  \end{enumerate}
  \item \textbf{return} the minimum in~\eqref{eq:top} over all $u \neq v' \in V$.
\end{enumerate}
\end{algorithm}

\begin{theorem}[$O(n^3)$ Weighted-Scan ERA and Overall Bounds]\label{thm:main}
Given precomputed $F_2, F_3$ (cached radii and incident edges/triangles), sorted lists $L[a,b]$ (Corollary~\ref{cor:cmp}), and RMQs (Lemma~\ref{lem:rmq}), Algorithm~\ref{alg:dec} ($\DEC(t)$) runs in $O(n^3)$ time and space. On an exact real-RAM, polygon burning is solved in $O(n^3)$ space and:
(1)~$O(n^3 \log^2 n)$ time for general simple polygons in strict general position;
(2)~$O(n^4)$ time for simple polygons in strict general position using only the geometric primitives~\cite{Oh19,GH89} of~\cite{BEL24} plus 1D RMQs~\cite{BFC00};
(3)~$O(n^3 \log n)$ time for arbitrary convex polygons without general position via symbolic power-diagram perturbation (in exact rational arithmetic on rational inputs).
\end{theorem}
\begin{proof}
\emph{Acyclicity and $\DEC(t)$ complexity.} Let $\ell(R) \in \{0,\dots,n-2\}$ count vertices strictly inside $R$'s open boundary arc. Caching vertex eccentricities makes Step~1 $O(n)$, and $O(n^2)$ bucketing of single-site states by $\ell$ avoids $O(n^3)$ overhead. The rank $2\ell + \mathbb{I}[|N|=2]$ strictly decreases along every transition. Caching radii and incident edges/triangles upon event creation ensures $\DEC(t)$ never recomputes distances. By Lemma~\ref{lem:rmq}(2), single-site split tests take $O(1)$ time ($O(n^3)$ total in Step~2(a)), storing an $O(1)$ backpointer ($\mathsf{LEAF}$ or winning $v'$); each pair's backward scan in Step~2(b) takes $O(n)$ time ($O(n^3)$ total), storing an $O(1)$ backpointer ($\mathsf{BASE}$ or winning $v'$). Step~3 takes $O(n^2)$ time.

\proofsubparagraph*{Parent to Children ($\DP \le \mathrm{OPT}$).}
Let $S$ be admissible for $R_2(a,b,p)$. By Lemma~\ref{lem:nest}(2), $b(a,b)[p,q_2] \subseteq R_2(a,b,p)$, so $d(S,x) \le t$ on $b(a,b)[p,q_2]$, and no $s \in S \setminus \{a,b\}$ ties $\{a,b\}$ at $p$ (strict general position~(2)--(3)). Walking along $b(a,b)$ toward $q_2$: if some site in $S \setminus \{a,b\}$ meets $b(a,b)[p,q_2]$, let $p' = F_3[a,b,v'] \in \operatorname{int}(P)$ be the first tie with $\{a,b\}$ (unique $v' \in S \setminus \{a,b\}$ by strict general position~(2)--(3)); then $d(v',p') \le t$, $\pos_{a,b}(p') > \pos_{a,b}(p)$, and Lemma~\ref{lem:nest}(3a) plus Isolation restrict $S$ to admissible child solutions overlapping in $\{v'\}$. Otherwise $q_2 \in \Vor(S)[a] \cap \Vor(S)[b]$ with $d(a,q_2) \le t$, and Lemma~\ref{lem:nest}(3b) plus Isolation restrict $S$ to disjoint-arc children $R_R(a,q_2)$ and $R_L(b,q_2)$. For $R_R(a,p)$, $|S| = 1$ sets $\DP_R[a][c] \leftarrow 1$ via Lemma~\ref{lem:rmq}(2); for $|S| \ge 2$, walking counterclockwise from $p$ hits a first exit $p' = F_2[v',a] \in \partial P^\circ(v',p)$ from $\Vor(S)[a]$ with $d(v',p') \le t$ and $\partial P(p',p)$ burned by $a$; Lemma~\ref{lem:nest}(3c) and Isolation restrict $S$ to $R_2(a,v',p')$ and $R_R(v',p')$ ($R_L$ is symmetric).

\proofsubparagraph*{Children to Parent ($\mathrm{OPT} \le \DP$).}
Let $S_A, S_B$ be admissible for child regions $A = \mathcal{R}(N_A,p_A,(x_A,y_A))$ and $B = \mathcal{R}(N_B,p_B,(x_B,y_B))$ of parent $R = \mathcal{R}(N,p,(x,y))$ with $d(N,p) \le t$, and set $S := S_A \cup S_B$. Then $N \subseteq S \subseteq V \cap \partial P(x,y)$ and $|S| \le |S_A| + |S_B| - |N_A \cap N_B|$ (subtracting $1$ when the child arcs share $\{v'\}$, and $0$ at non-vertex $q_2$). To certify burn paths $\pi(u,p)$ in $\Vor(S)$, it suffices that $d(s,p) \ge d(u,p)$ for all $s \in S$ and $u \in N$. Since $S$ covers $A \cup B$ in time $t$ and Lemma~\ref{lem:nest}(3e) gives $R \setminus (A \cup B) \subseteq W \cup \Sigma_{\mathrm{res}}$ with $W$ open and $\partial\overline{W} \subseteq \Sigma_{\mathrm{res}}$, showing that $N$ burns $\Sigma_{\mathrm{res}}$ in time $t$ lets Lemma~\ref{lem:rmq}(1) on $\overline{W}$ cover $R \setminus (A \cup B)$:
\begin{itemize}
  \item \emph{Two-site split ($R_2(a,b,p)$ at $v' \in V \cap \partial P^\circ(a,b)$, $p' = F_3[a,b,v']$, $\pos_{a,b}(p) \le \pos_{a,b}(p')$, $d(v',p') \le t$):} Here $A = R_2(a,v',p')$ and $B = R_2(v',b,p')$. Take $s \in S_A$: $s=a$ is immediate, and $s=v'$ gives $d(v',p) \ge d(a,p)$ by Theorem~\ref{thm:sign}(3). For $s \in S_A \cap \partial P^\circ(a,v')$, the curve $\gamma := \pi(s,p) \cup b(a,b)[p,q_1]$ joins $s$ to $q_1$ alternating with $(a,v')$ and therefore hits $\pi(a,p')\cup\pi(v',p')$ at some $x$. On $b(a,b)[p,q_1]\setminus\{p'\}$, Theorem~\ref{thm:sign}(2) gives $d(v',z) > d(a,z)$ (so $z \notin \pi(v',p')$) and Lemma~\ref{lem:nest}(2) gives $C(p') \cap b(a,b) = \{p'\}$ (so $z \notin \pi(a,p')$); hence $x \in \pi(s,p)$ (even when $x=p'=p$). Burn paths in $\Vor(S_A)$ give $d(s,p) \ge \min(d(a,p),d(v',p)) = d(a,p)$. Symmetrically, for $s \in S_B \cap \partial P^\circ(v',b)$, $\pi(s,p)\cup b(a,b)[p,q_1]$ hits $\pi(v',p')\cup\pi(b,p')$ on $\pi(s,p)$, giving $d(s,p) \ge d(b,p)=d(a,p)$. Finally, $\Sigma_{\mathrm{res}} = C(p) \cup C(p')$ satisfies $d(\{a,b\},\cdot) \le \max(d(a,p),d(a,p')) \le t$.
  \item \emph{Base split ($R_2(a,b,p)$ at $q_2 = F_2[a,b]$, $d(a,q_2) \le t$):} Here $A = R_R(a,q_2)$ and $B = R_L(b,q_2)$. For $s \in S_A \cap \partial P^\circ(a,q_2)$, $\pi(s,p) \cup b(a,b)[p,q_1]$ joins $s$ to $q_1$ alternating with $(a,q_2)$ and hits $\pi(a,q_2)$ at $x$; since $\pi(a,q_2) \cap b(a,b) = \{q_2\}$ (Lemma~\ref{lem:nest}(2)), $x \in \pi(s,p)$ and $d(s,p) \ge d(a,p)$. Symmetrically, for $s \in S_B \cap \partial P^\circ(q_2,b)$, $\pi(s,p)$ hits $\pi(b,q_2)$, giving $d(s,p) \ge d(b,p) = d(a,p)$. Also $\Sigma_{\mathrm{res}} = C(p) \cup C(q_2)$ is burned by $\{a,b\}$ in time $\le t$.
  \item \emph{Right single-site split ($R_R(a,p)$ at $v' \in V \cap \partial P^\circ(a,p)$, $p'=F_2[v',a] \in \partial P^\circ(v',p)$, $d(v',p') \le t$, $\partial P(p',p)$ burned by $a$):} Here $A = R_R(v',p')$, $B = R_2(a,v',p')$, and $d(v',p) \ge d(a,p)$ by Lemma~\ref{lem:rmq}(2). Alternating pairs $v',s,p',p$ (for $s \in S_A \cap \partial P^\circ(v',p')$) and $a,s,v',p$ (for $s \in S_B \cap \partial P^\circ(a,v')$) force $\pi(s,p)$ to hit $\pi(v',p')$ or $\pi(a,p')\cup\pi(v',p')$, yielding $d(s,p) \ge d(a,p)$. Also $\{a\}$ burns $\Sigma_{\mathrm{res}} = \pi(a,p)\cup\pi(a,p')\cup\partial P(p',p)$ in time $\le t$.
  \item \emph{Left single-site split ($R_L(b,p)$ at $v' \in V \cap \partial P^\circ(p,b)$, $p'=F_2[b,v'] \in \partial P^\circ(p,v')$, $d(v',p') \le t$, $\partial P(p,p')$ burned by $b$):} Here $A = R_L(v',p')$, $B = R_2(v',b,p')$, and $d(v',p) \ge d(b,p)$ by Lemma~\ref{lem:rmq}(2) on $(b,v')$. Alternating pairs $p,p',s,v'$ (for $s \in S_A \cap \partial P^\circ(p',v')$) and $p,v',s,b$ (for $s \in S_B \cap \partial P^\circ(v',b)$) force $\pi(s,p)$ to hit $\pi(v',p')$ or $\pi(v',p')\cup\pi(b,p')$, yielding $d(s,p) \ge d(b,p)$. Also $\{b\}$ burns $\Sigma_{\mathrm{res}} = \pi(b,p)\cup\pi(b,p')\cup\partial P(p,p')$ in time $\le t$.
\end{itemize}

\proofsubparagraph*{Bounds for Parts (1) and (2).}
Sorting $|\mathcal{F}| = O(n^3)$ radii and $O(\log n)$ calls to $\DEC(t)$ take $O(n^3\log n)$ time. For~(1), Theorem~\ref{thm:sign}(1) checks existence in $O(\log n)$ time~\cite{GH89}, Lemma~1 of~\cite{Liu20} computes $F_2, F_3$ in $O(n^3\log^2 n)$ time, and Corollary~\ref{cor:cmp} sorts $L[a,b]$ in $O(n^3\log^2 n)$ time. For~(2), invoking Oh's diagram~\cite{Oh19} per triple ($O(n)$ time and reused $O(n)$ space, $O(n^4)$ total) plus~\cite{GH89} gives $O(n^4)$ time and $O(n^3)$ space.

\proofsubparagraph*{Part (3): Arbitrary Convex Polygons via Symbolic Power Perturbation.}
Let $P$ be any convex polygon with $n$ distinct clockwise vertices $V=(v_0,\dots,v_{n-1})$ and nonempty interior (allowing cocircular vertices, symmetries, boundary circumcenters, and collinear $180^\circ$ vertices). For $\varepsilon > 0$, assign weights $\varepsilon_i := \varepsilon^{n-i}$ ($0 \le i < n$) and power distances $d_\varepsilon^2(v_i,q) := \|v_i - q\|^2 + \varepsilon^{n-i}$ with power Voronoi diagram $\Vor_\varepsilon(U)$. Every pairwise difference $h_{a,b}^\varepsilon(q) := d_\varepsilon^2(a,q) - d_\varepsilon^2(b,q) = 2(b-a)\cdot q + (\|a\|^2 - \|b\|^2) + (\varepsilon_a - \varepsilon_b)$ is affine in $q$, giving a linear power bisector $\ell_\varepsilon(a,b) = \{h_{a,b}^\varepsilon = 0\}$ parallel to $\ell(a,b)$. Every predicate evaluates the sign of a linear form $c_0 + \sum_{i \in I} c_i \varepsilon^{n-i}$ ($|I| \le 4$), which is constant on $(0,\varepsilon_0(P))$ for some uniform $\varepsilon_0(P) \in (0,1]$ and computed in $O(1)$ operations by taking $\operatorname{sgn}(c_0)$ if $c_0 \neq 0$, else $\operatorname{sgn}(c_{\max\{i \in I : c_i \neq 0\}})$, without instantiating $\varepsilon$. For non-collinear $\{a,b,c\}$, the unique power center $p_\varepsilon = F_3^\varepsilon[a,b,c] = p_0 + \Delta p$ has closed-form shift
\[
  \Delta p = \frac{1}{2\det(b-a,c-a)}\bigl(\varepsilon_a (c-b)^\perp - \varepsilon_b (c-a)^\perp + \varepsilon_c (b-a)^\perp\bigr), \qquad (x,y)^\perp := (-y,x).
\]
As established in Lemma~\ref{lem:convex-eps} (Appendix~\ref{app:convex}), on $(0,\varepsilon_0(P))$: (i)~the power diagram $\Vor_\varepsilon$ satisfies strict general position~(1)--(3), each $F_2^\varepsilon[a,b]$ is found in $O(\log n)$ time via sign-based binary search, existence of $F_3^\varepsilon[a,b,v'] \in \operatorname{int}(P)$ takes $O(1)$ time, and sorting $L[a,b]$ by the $3$-term linear key $\mathbf{u}\cdot p_\varepsilon$ ($\mathbf{u} := (b-a)^\perp$) takes $O(n\log n)$ time per pair; (ii)~evaluating radii via squared limit Euclidean distance $\|a - \std(p_\varepsilon)\|^2 \le t^2$ ($\std(p_\varepsilon) := \lim_{\varepsilon \to 0^+} p_\varepsilon \in P$) keeps all arithmetic rational on rational inputs and yields $\max_{q \in P} d(U,q) \in \mathcal{F}^\varepsilon$ for every nonempty $U \subseteq V$; and (iii)~limit regions $\std(R_\varepsilon) := \bigcap_{\delta > 0} \overline{\bigcup_{0 < \varepsilon < \delta} R(\varepsilon)}$ commute with finite unions and convex hulls, every Isolation and Gluing transition preserves $\varepsilon$-admissibility (perturbed nearness at $p_\varepsilon$ plus unperturbed coverage of $\std(R_\varepsilon)$), and Algorithm~\ref{alg:dec} evaluated with these $\varepsilon$-predicates and limit radii computes $\opt(t)$ exactly. Total time is $O(n^2 \log n)$ for $F_2^\varepsilon$, $O(n^3)$ for $F_3^\varepsilon$, and $O(n^3 \log n)$ for sorting $L[a,b]$, sorting $\mathcal{F}^\varepsilon$, and $O(\log n)$ calls to $\DEC(t)$, in $O(n^3)$ space.
\end{proof}

\section{Extensions: General \texorpdfstring{$k=2$}{k=2} and Low-Space \texorpdfstring{$\DEC$}{DEC} with Witness Recovery}\label{sec:ext}

\begin{proposition}[Fixed $k = 2$, Arbitrary Simple Polygons]\label{prop:k2}
For $k = 2$ and any simple polygon $P$ (without general position), polygon burning is solved in $O(n^2 \log^2 n)$ time using only shortest-path maps~\cite{GHLST87} (and $O(n^2 \log n)$ time for arbitrary convex polygons), in $O(n^2)$ space.
\end{proposition}
\begin{proof}
\emph{Preprocessing.} Pretriangulate $P$, compute $\SPM(u)$ for every $u \in V$ in $O(n)$ time~\cite{GHLST87} ($O(n^2)$ total time and space), and build Lemma~\ref{lem:rmq}(2)'s RMQs. For each $u \in V$ and edge $e \subset \partial P$, store the ordered elementary intervals of $\SPM(u) \cap e$ ($O(n)$ total per $u$), with anchor $r_u$ and prefix length $c_u$ giving $d(u,x) = c_u + \|r_u - x\|$.

\emph{Nested binary search.} Fix $\{a,b\} \subset V$. By Lemma~\ref{lem:rmq}(2), $h(x) = d(a,x) - d(b,x)$ is nondecreasing on $\partial P(a,b)$ with a nonempty zero set (point or closed interval) in $\partial P^\circ(a,b)$. To locate a zero $q_2 \in \partial P^\circ(a,b)$, run three nested binary searches, stopping immediately if a probe hits $h(x)=0$ and otherwise maintaining $h(L) < 0 < h(R)$: (1)~over vertices of $\partial P(a,b)$ ($O(\log n)$) to isolate an edge $e = v_i v_{i+1}$; (2)~over breakpoints of $\SPM(a) \cap e$, evaluating $d(b,x)$ via binary search in $\SPM(b) \cap e$ ($O(\log^2 n)$ total), to isolate an $\SPM(a)$-interval $[L_a, R_a] \subseteq e$; and (3)~over breakpoints of $\SPM(b) \cap [L_a, R_a]$ ($O(\log n)$), retaining $L_a, R_a$, to obtain a common elementary interval $[L,R]$ with $h(L) < 0 < h(R)$ on which $d(a,x)=c_a+\|r_a-x\|$ and $d(b,x)=c_b+\|r_b-x\|$.

\emph{Non-degeneracy of the squared equation.} Since $h(L) < 0 < h(R)$, set $\Delta := c_b - c_a$. If $\Delta = 0$, $h(x)=0$ reduces to the non-degenerate linear equation $\|r_a - x\|^2 = \|r_b - x\|^2$. If $\Delta \neq 0$, parametrizing $x(s) = L + s\hat{u}$ along $e$ and squaring $\|r_a - x(s)\| - \Delta = \|r_b - x(s)\|$ twice yields the degree-$\le 2$ polynomial $4\Delta^2\|r_a - x(s)\|^2 - (\|r_a - x(s)\|^2 - \|r_b - x(s)\|^2 + \Delta^2)^2$, which vanishes identically iff $r_a, r_b$ lie on the supporting line $\ell_e$ of $e$ with $\|r_b - r_a\| = |\Delta|$. Because vertices $r_a, r_b \in V$ lie outside $(L,R)$, they lie either on the same side of $(L,R)$ (making $h$ constant) or on opposite sides (giving $\|r_a-x\|+\|r_b-x\| = |\Delta|$, hence $h(x) = -2\|r_b-x\| \le 0$ if $\Delta > 0$ and $h(x) = 2\|r_a-x\| \ge 0$ if $\Delta < 0$), both contradicting $h(L) < 0 < h(R)$. Thus the $\le 2$ roots in $(L,R)$ are computed and verified unsquared in $O(1)$ time (for convex $P$, Step~(1) plus one linear equation takes $O(\log n)$ time).

\emph{Evaluation and complexity.} Symmetrically locate a zero $q_1 \in \partial P^\circ(b,a)$. By Lemma~\ref{lem:rmq}(2), $a$ is weakly nearest on $\partial P(q_1,q_2)$ and $b$ on $\partial P(q_2,q_1)$ even on zero plateaus. Lemma~\ref{lem:rmq}(1) on $K = P$ and edge convexity express $\max_{q \in P} d(\{a,b\}, q)$ as the maximum of $d(a,q_1)$, $d(a,q_2)$, $\max_{w \in V \cap \partial P^\circ(q_1,q_2)} d(a,w)$, and $\max_{w \in V \cap \partial P^\circ(q_2,q_1)} d(b,w)$, evaluated in $O(1)$ time via Lemma~\ref{lem:rmq}(2). Minimizing over all $\binom{n}{2}$ pairs takes $O(n^2 \log^2 n)$ time ($O(n^2 \log n)$ convex) and $O(n^2)$ space.
\end{proof}

\begin{proposition}[Budget-Inverted Decision and $O(kn^2)$-Space Witness Reconstruction]\label{prop:space}
For fixed $t \ge 0$ and $k \ge 1$, capping DP values at $k+1$ and storing $\FAR[a,b,j]$ with an $O(1)$ witness backpointer ($2 \le j \le k$) decides $\opt(t) \le k$ and, when feasible, reconstructs a minimum-cardinality witness $U \subseteq V$ ($|U| = \opt(t) \le k$) in $O(n)$ time ($4|U|-4$ recursive calls for $|U| \ge 2$). The routine uses $O(kn^2)$ working space and runs in $O(n^3 \log^2 n)$ time for simple polygons in strict general position (recomputing $F_3$ on the fly) and $O(n^3 \log(k+1))$ time for arbitrary convex polygons without general position ($O(n^2)$ for $k=1$).
\end{proposition}
\begin{proof}
\emph{Algorithm.} Fix $t \ge 0$ and $k \ge 1$ (using Theorem~\ref{thm:main}(3)'s $O(1)$ symbolic power predicates and linear keys on arbitrary convex polygons, or~\cite{Liu20} and Corollary~\ref{cor:cmp} on simple polygons in strict general position).
\emph{Step~0:} If some $u^* \in V$ has $\max_{w \in V} d(u^*,w) \le t$ (Lemma~\ref{lem:rmq}(1)), return \textsf{YES} with $\{u^*\}$; else if $k=1$, return \textsf{NO}. For $k \ge 2$, cap all DP values at $k+1$ (sound since child costs are $\ge 1$, $\ge 2$ for two-site children, and at most $1$ is subtracted). Initialize $\DP_R, \DP_L, \mathrm{MIN}_{q_1} \leftarrow k+1$ and $\FAR[a,b,j] \leftarrow \bot$ ($-\infty$) for $a \neq b \in V$, $2 \le j \le k$. Each non-$\bot$ entry stores $\mathsf{Q2}$ or $(w^*,p^*,d(a,p^*),\tau(p^*))$ with $p^*=F_3[a,b,w^*]$ and cached triangle $\tau(p^*)$ (or the $3$-term linear $\varepsilon$-key of $\mathbf{u}\cdot p^*_\varepsilon$ for convex $P$), plus backpointer $\mathrm{W}[a,b,j] \in \{\mathsf{BASE}\} \cup (V \times \{2,\dots,k\}^2)$; store single-site backpointers $\mathrm{BP}_R[a][c], \mathrm{BP}_L[b][c] \in \{\mathsf{LEAF}\} \cup V$. Failed binary searches over $j \in \{2,\dots,k\}$ return $k+1$. For $\ell = 0,\dots,n-2$:
\begin{enumerate}[1.]
  \item \emph{Single-site:} Compute capped $\DP_R[a][c], \DP_L[b][c]$ at level $\ell$ as in Algorithm~\ref{alg:dec}, recording $\mathrm{BP}_R,\mathrm{BP}_L$ and reading $\mathrm{MIN}_{q_1}[a][v']$ (resp.\ $\mathrm{MIN}_{q_1}[v'][b]$) in $O(1)$ time \emph{only after verifying} the explicit radius guard $d(a,q_1(a,v')) \le t$ (resp.\ $d(v',q_1(v',b)) \le t$).
  \item \emph{Two-site:} For each $(a,b)$ with $|V \cap \partial P^\circ(a,b)| = \ell$:
  (a)~\emph{Base:} $b_0 := k+1$ if $d(a,q_2) > t$, else $\min(\DP_R[a][b]+\DP_L[b][a], k+1)$; if $b_0 \le k$, set $\FAR[a,b,b_0] \leftarrow \mathsf{Q2}$, $\mathrm{W}[a,b,b_0] \leftarrow \mathsf{BASE}$, and $\mathrm{MIN}_{q_1}[a][b] \leftarrow \min(\mathrm{MIN}_{q_1}[a][b],b_0)$.
  (b)~\emph{Transitions:} for each $v' \in V \cap \partial P^\circ(a,b)$ with $p' = F_3[a,b,v']$ existing and $d(v',p') \le t$, binary search for the smallest $j_1, j_2 \in \{2,\dots,k\}$ with $\pos_{a,v'}(p') \le \FAR[a,v',j_1]$ and $\pos_{v',b}(p') \le \FAR[v',b,j_2]$; if $j = j_1 + j_2 - 1 \le k$, form record $r'$ for $p'$, update $\FAR[a,b,j] \leftarrow r'$ and $\mathrm{W}[a,b,j] \leftarrow (v',j_1,j_2)$ whenever $r' > \FAR[a,b,j]$, and update $\mathrm{MIN}_{q_1}[a][b] \leftarrow \min(\mathrm{MIN}_{q_1}[a][b], j)$.
  (c)~\emph{Prefix-max:} for $j = 3,\dots,k$, if $\FAR[a,b,j-1] > \FAR[a,b,j]$, copy $(\FAR,\mathrm{W})[a,b,j] \leftarrow (\FAR,\mathrm{W})[a,b,j-1]$.
\end{enumerate}
\emph{Step~3:} Minimize $m^* := \DP_L[v'][u] + \mathrm{MIN}_{q_1}[v'][u] - 1$ over $u \neq v' \in V$ with $p'=F_2[u,v']=q_1(v',u)$ passing $d(u,p') \le t$ and $\max_{w \in V \cap \partial P^\circ(u,p')} d(u,w) \le t$. If $m^* > k$, return \textsf{NO}. Else from a minimizing $(u,v')$, emit $u,v'$ and call $\textsc{Rec}_L(v',u)$ and $\textsc{Rec}_2(v',u, j_0)$ ($j_0 = \mathrm{MIN}_{q_1}[v'][u]$): $\textsc{Rec}_R(a,c)$ returns on $\mathsf{LEAF}$ and else emits $v'=\mathrm{BP}_R[a][c]$, calling $\textsc{Rec}_R(v',a)$ and $\textsc{Rec}_2(a,v',j')$ ($j'=\mathrm{MIN}_{q_1}[a][v']$; $\textsc{Rec}_L$ symmetric); $\textsc{Rec}_2(a,b,j)$ calls $\textsc{Rec}_R(a,b)$ and $\textsc{Rec}_L(b,a)$ on $\mathsf{BASE}$, and else emits $v'$, calling $\textsc{Rec}_2(a,v',j_1)$ and $\textsc{Rec}_2(v',b,j_2)$ for $(v',j_1,j_2)=\mathrm{W}[a,b,j]$.

\proofsubparagraph*{Inductive Invariant.}
Step~0 handles $\opt(t)=1$ and $k=1$. For $k \ge 2$ and $p \in I_{a,b}(t) := \{x \in b(a,b) : d(a,x) \le t\}$, let $H_{a,b}(p) \in \{2,\dots,k+1\}$ be~\eqref{eq:suf} capped at $k+1$ using true capped child values at discrete queries $p'=F_3[a,b,v']$ (matching $\min(\DP_2(a,b,p), k+1)$ on discrete queries in $I_{a,b}(t)$). We prove by induction on $\ell \in \{0,\dots,n-2\}$ that after level $\ell$: (i)~$\DP_R, \DP_L$ at levels $\le \ell$ equal their true capped values and $\textsc{Rec}_R/\textsc{Rec}_L$ return admissible single-site sets of size $\le \DP_R/\DP_L$; (ii)~for every $(a,b)$ of level $\le \ell$, $j \in \{2,\dots,k\}$, and $p \in I_{a,b}(t)$, $H_{a,b}(p) \le j \iff \pos_{a,b}(p) \le \FAR[a,b,j]$, and whenever $\FAR[a,b,j] \neq \bot$, $\textsc{Rec}_2(a,b,j)$ (together with $\{a,b\}$) returns a set $S_{a,b,j}$ of size $\le j$ admissible for $R_2(a,b,p)$ \emph{for all} $p \in I_{a,b}(t)$ with $\pos_{a,b}(p) \le \FAR[a,b,j]$; and (iii)~$\mathrm{MIN}_{q_1}[a][b] = \min(\{j \le k : \FAR[a,b,j] \neq \bot\} \cup \{k+1\})$. Although $\mathrm{MIN}_{q_1}[x][y]$ may be finite when $d(x,q_1) > t$, whenever the explicit guard $d(x,q_1) \le t$ passes, $q_1 \in I_{x,y}(t)$ precedes every non-$\bot$ record; hence $\mathrm{MIN}_{q_1}[x][y] = \min(\DP_2(x,y,q_1),k+1)$ and $S_{x,y,\mathrm{MIN}_{q_1}[x][y]}$ is admissible for $R_2(x,y,q_1)$.

\proofsubparagraph*{Inductive Step and Witness Soundness.}
At level $\ell$, Step~1 is exact by single-site gluing (Theorem~\ref{thm:main}). For each affordable $v'$ in Step~2(b), $p' \in I_{a,v'}(t) \cap I_{v',b}(t)$ is a lower-level discrete query, so induction yields exact $j_1, j_2$, and~\eqref{eq:suf} makes $\{p \in I_{a,b}(t) : H_{a,b}(p) \le j\}$ the union of initial segments tracked by Steps~2(a)--(c). For witness soundness in~(ii), any non-$\bot$ entry $\FAR[a,b,j]$ (including entries copied in Step~2(c), which preserve budget $\le j-1 < j$) satisfies either: (a)~$\mathrm{W}[a,b,j] = \mathsf{BASE}$, so $\FAR[a,b,j] = \mathsf{Q2}$, $d(a,q_2) \le t$, and $\DP_R[a][b]+\DP_L[b][a] \le j$, whence Base-split gluing makes $S_A \cup S_B$ (size $\le j$) admissible for all $p \in I_{a,b}(t)$; or (b)~$\mathrm{W}[a,b,j] = (v',j_1,j_2)$, so $d(v',p') \le t$, $j_1+j_2-1 \le j$, $\pos_{a,v'}(p') \le \FAR[a,v',j_1]$, and $\pos_{v',b}(p') \le \FAR[v',b,j_2]$, whence induction yields child sets admissible at $p'$ and Two-site split gluing makes $S_A \cup S_B$ (size $\le j$) admissible for all $p \in I_{a,b}(t)$ with $\pos_{a,b}(p) \le \pos_{a,b}(p') = \FAR[a,b,j]$. Step~3 computes $m^* = \min(\opt(t),k+1)$ and reconstructs a feasible $U$ with $\opt(t) \le |U| \le m^* = \opt(t)$ in $4|U|-4$ constant-time calls (Theorem~\ref{thm:dec}), taking $O(n)$ time without geometric queries.

\proofsubparagraph*{Complexity.}
Space is $O(n^2)$ for $F_2$ ($k \ge 2$), $\DP_R,\DP_L,\mathrm{BP}_R,\mathrm{BP}_L,\mathrm{MIN}_{q_1}$, and RMQs; $O(kn^2)$ for $\FAR$ and $\mathrm{W}$; and $O(n)$ for~\cite{GH89,Liu20}. Time is $O(n^2)$ for $k=1$; for $k \ge 2$, precomputing $F_2$ takes $O(n^2\log^2 n)$ (simple) or $O(n^2\log n)$ (convex), and $O(n^3)$ triples take $O(\log^2 n + \log n + \log k\log n) = O(\log^2 n)$ each in simple $P$ (including $O(\log n)$ point location for $\tau(p')$, $O(n^3\log^2 n)$ total) and $O(\log k)$ each plus $O(kn^2)$ propagation in convex $P$ ($O(n^3\log(k+1))$ total). (Storing all $|\mathcal{F}|=O(n^3)$ radii for optimization still uses $O(n^3)$ space without implicit selection.)
\end{proof}

\section{Degeneracies and Open Problems}\label{sec:audit}

\subparagraph*{Nonconvex Degeneracies and~\cite{BEL24}.}
While Theorem~\ref{thm:main}(3) removes general position on convex polygons, nonconvex polygons admit richer degeneracies. Bruss, Evans, and Li~\cite{BEL24} assume only condition~(1), omitting $3$-way boundary and $4$-way interior ties; when condition~(1) fails at a reflex vertex $w$ ($d(u,w)=d(v,w)$, creating a $2$D equidistant pocket $A$; Fig.~4 of~\cite{BEL24}), Appendix~A of~\cite{BEL24} assigns $A$ to one of $\{u,v\}$, yet Appendix~\ref{app:gap} (Figure~\ref{fig:gap}) exhibits a $6$-vertex polygon where $z \in A$ creates a \emph{$1$D hyperbolic continuum} of unperturbed triple ties in $A$ with none in $P \setminus A$. We also make $d(u,p') \le t$ explicit (omitted in ERA Step~4 of~\cite{BEL24}), replace their $O(n^6)$ table via Lemma~\ref{lem:rmq}(2), and collect minor notes in Appendix~\ref{app:gap}.

\subparagraph*{Open Problems.}
(1)~\emph{Subcubic burning:} Perturbing $n$ cocircular vertices gives $|\mathcal{F}|=\Theta(n^3)$ inside convex $P$, but event count gives no lower bound; can convex or simple polygons be burned in $o(n^3)$ time?
(2)~\emph{Shaving $\log n$:} Pairing $O(\log n)$ center/bisector queries~\cite{Wan23} and implicit additively weighted queries~\cite{BW26} (cached $F_2$) with $O(n)$-size two-site diagrams~\cite{Oh19} swept in $O(n\log n)$ per pair suggests an $O(n^3\log n)$ route pending verification of hypotheses and breakpoints in~\cite{Wan23,BW26}; can $O(n^3\log n)$ or $O(n^3)$ be achieved?
(3)~Can $k=3$ be solved in $o(n^3)$ time?
(4)~Can~\cite{Liu20} and Corollary~\ref{cor:cmp} support symbolic perturbation on degenerate nonconvex polygons?

\subparagraph*{AI Assistance Statement.}
AI tools assisted with prose editing, \LaTeX/TikZ formatting, and proof-checking; the authors directed the work, verified all proofs, calculations, and citations, and take full responsibility.

\bibliography{arxiv_main}

\clearpage
\appendix
\section{Symbolic Power-Diagram Perturbation and \texorpdfstring{$\varepsilon$}{epsilon}-DP Invariants}\label{app:convex}

We prove the full geometric, limit, and per-transition invariants underlying Theorem~\ref{thm:main}(3) for an arbitrary convex polygon $P$ with $n$ distinct clockwise vertices $V = (v_0,\dots,v_{n-1})$ and nonempty interior (allowing collinear $180^\circ$ vertices, cocircular vertices, symmetries, and boundary circumcenters). \emph{Roadmap:} Lemma~\ref{lem:convex-eps} proceeds in three stages---Part~(1) establishes strict general position and exact rational $O(1)$ predicates on a uniform interval $(0,\varepsilon_0(P))$; Part~(2) proves that topological upper limits commute with finite unions, convex hulls, and every DP partition, placing every burning radius in $\mathcal{F}^\varepsilon$; and Part~(3) proves $\varepsilon$-Isolation and establishes exactness of Algorithm~\ref{alg:dec} and~\eqref{eq:top} by rank induction across all four transition types. Recall the weights $\varepsilon_i := \varepsilon^{n-i}$ ($0 \le i < n$), power distances $d_\varepsilon^2(v_i,q) := \|v_i - q\|^2 + \varepsilon^{n-i}$, power Voronoi cells $\Vor_\varepsilon(U)[u] := \{q \in P : d_\varepsilon^2(u,q) \le d_\varepsilon^2(v,q)\ \forall v \in U\}$, pairwise affine differences $h_{a,b}^\varepsilon(q) := d_\varepsilon^2(a,q) - d_\varepsilon^2(b,q) = 2(b-a)\cdot q + (\|a\|^2 - \|b\|^2) + (\varepsilon_a - \varepsilon_b)$, and power bisectors $\ell_\varepsilon(a,b) := \{q \in \mathbb{R}^2 : h_{a,b}^\varepsilon(q) = 0\}$.

For any family of compact subsets $X(\varepsilon) \subseteq P$ parameterized by $\varepsilon \in (0,\varepsilon_0(P))$, define its upper limit $\std(X_\varepsilon) := \bigcap_{\delta > 0} \overline{\bigcup_{0 < \varepsilon < \delta} X(\varepsilon)}$; for a convergent point $p(\varepsilon) \in P$, write $\std(p_\varepsilon) := \lim_{\varepsilon \to 0^+} p(\varepsilon)$. For every perturbed DP region $R(\varepsilon) = \mathcal{R}^\varepsilon(N,p(\varepsilon),(x(\varepsilon),y(\varepsilon)))$ (using straight segments $\overline{u p(\varepsilon)}$ in convex $P$) and threshold $t \ge 0$, define $S \subseteq V$ to be \emph{$\varepsilon$-admissible} for $R(\varepsilon)$ at $t$ if:
\begin{enumerate}[(1)]
  \item $N \subseteq S \subseteq V \cap \partial P(x(\varepsilon), y(\varepsilon))$ (which is constant on $(0,\varepsilon_0(P))$);
  \item every $u \in N$ is weakly $\varepsilon$-nearest at $p(\varepsilon)$ among $S$ for all $\varepsilon \in (0,\varepsilon_0(P))$, i.e., $f_{u,s}^\varepsilon(p(\varepsilon)) := d_\varepsilon^2(u,p(\varepsilon)) - d_\varepsilon^2(s,p(\varepsilon)) \le 0$ for all $s \in S$;
  \item $\max_{q \in \std(R_\varepsilon)} d(S,q) \le t$.
\end{enumerate}

\begin{lemma}[$\varepsilon$-DP Invariants for Arbitrary Convex Polygons]\label{lem:convex-eps}
There exists $\varepsilon_0(P) \in (0,1]$ such that for all $\varepsilon \in (0,\varepsilon_0(P))$:
\begin{enumerate}[1.]
  \item \emph{(Strict general position and exact rational predicates)} Every geometric predicate reduces in $O(1)$ arithmetic operations to the sign of a linear form $c_0 + \sum_{i \in I} c_i \varepsilon^{n-i}$ ($|I| \le 4$), constant on $(0,\varepsilon_0(P))$. No vertex lies on $\ell_\varepsilon(a,b)$; $\ell_\varepsilon(a,b) \cap \partial P$ consists of two non-vertex points $q_1^\varepsilon = F_2^\varepsilon[b,a] \in \partial P^\circ(b,a)$ and $q_2^\varepsilon = F_2^\varepsilon[a,b] \in \partial P^\circ(a,b)$, each located in $O(\log n)$ time with affine edge parameter $s_\varepsilon$; no $F_3^\varepsilon[a,b,c]$ lies on $\partial P$ or ties a fourth vertex; existence of $F_3^\varepsilon[a,b,v'] \in \operatorname{int}(P)$ takes $O(1)$ time; sorting $L[a,b]$ by the $3$-term linear key $\mathbf{u}\cdot p_\varepsilon$ ($\mathbf{u} := (b-a)^\perp$) has no ties and takes $O(n\log n)$ time per pair; and all predicates and squared limit radii $\|u - \std(p_\varepsilon)\|^2$ are rational in vertex coordinates.
  \item \emph{(Limit commutation and candidate radii)} For compact families $X(\varepsilon), Y(\varepsilon) \subseteq P$, $X(\varepsilon) \subseteq Y(\varepsilon)$ implies $\std(X_\varepsilon) \subseteq \std(Y_\varepsilon)$, $\std(X_\varepsilon \cup Y_\varepsilon) = \std(X_\varepsilon) \cup \std(Y_\varepsilon)$, and $\std(\operatorname{conv}\{z_1(\varepsilon),\dots,z_r(\varepsilon)\})$ equals $\operatorname{conv}\{\std(z_1),\dots,\std(z_r)\}$. Consequently, $\std(\cdot)$ commutes with every top-level and DP child/residual partition, and for every nonempty $U \subseteq V$, $\max_{q \in P} d(U,q) \in \mathcal{F}^\varepsilon := \mathcal{F}_1 \cup \mathcal{F}_2^\varepsilon \cup \mathcal{F}_3^\varepsilon$, where $\mathcal{F}_2^\varepsilon$ and $\mathcal{F}_3^\varepsilon$ store limit Euclidean radii $\|u - \std(p_\varepsilon)\|$.
  \item \emph{(Exactness of the $\varepsilon$-predicate DP)} For every $t \ge 0$, Algorithm~\ref{alg:dec} evaluated with the $\varepsilon$-predicates and squared limit-radius tests computes, for every DP state $R(\varepsilon)$, the exact minimum cardinality $\min\{|S| : S\text{ is }\varepsilon\text{-admissible for } R(\varepsilon)\text{ at } t\}$ (with $\min\emptyset = \infty$), and its top-level equation~\eqref{eq:top} returns $\opt(t)$.
\end{enumerate}
\end{lemma}
\begin{proof}
\emph{Part~(1): Predicates, Bisectors, and Power Centers.}
Because there are finitely many site tuples and polygon edges, finitely many linear forms $c_0 + \sum_{i \in I} c_i \varepsilon^{n-i}$ ($|I| \le 4$) arise; choosing $\varepsilon_0(P) \in (0,1]$ below the smallest positive real root of all nonzero forms ensures every nonzero form maintains constant sign on $(0,\varepsilon_0(P))$, namely $\operatorname{sgn}(c_0)$ if $c_0 \neq 0$ and $\operatorname{sgn}(c_{\max\{i \in I : c_i \neq 0\}})$ otherwise, computed in $O(1)$ operations.

\emph{Bisectors and $F_2^\varepsilon$.} For $a \neq b \in V$ and $w \in V \setminus \{a,b\}$, $h_{a,b}^\varepsilon(w)$ contains $\varepsilon_a - \varepsilon_b \not\equiv 0$, so $w \notin \ell_\varepsilon(a,b)$ (strict general position~(1)). Since $h_{a,b}^\varepsilon(a) = -\|a-b\|^2 + \varepsilon_a - \varepsilon_b < 0$ and $h_{a,b}^\varepsilon(b) = \|a-b\|^2 + \varepsilon_a - \varepsilon_b > 0$ on $(0,\varepsilon_0(P))$, $\ell_\varepsilon(a,b)$ strictly separates $a$ and $b$ in convex $P$ and contains no vertex, hence cannot contain an edge of $\partial P$. Thus $\ell_\varepsilon(a,b) \cap P = [q_1^\varepsilon, q_2^\varepsilon]$ is a chord whose open interior lies in $\operatorname{int}(P)$ and whose endpoints $q_2^\varepsilon = F_2^\varepsilon[a,b] \in \partial P^\circ(a,b)$ and $q_1^\varepsilon = F_2^\varepsilon[b,a] \in \partial P^\circ(b,a)$ are the sole intersections of $\ell_\varepsilon(a,b)$ with $\partial P$. Consequently, $h_{a,b}^\varepsilon$ is negative on $\partial P(a,q_2^\varepsilon) \setminus \{q_2^\varepsilon\}$ and positive on $\partial P(q_2^\varepsilon,b) \setminus \{q_2^\varepsilon\}$, so binary search on the sign of $h_{a,b}^\varepsilon(v_i)$ over vertices of $\partial P(a,b)$ finds the unique edge $e = v_i v_{i+1}$ with $h_{a,b}^\varepsilon(v_i) < 0 < h_{a,b}^\varepsilon(v_{i+1})$ in $O(\log n)$ time. Its denominator $D := h_{a,b}^\varepsilon(v_{i+1}) - h_{a,b}^\varepsilon(v_i) = 2(b-a)\cdot(v_{i+1}-v_i) = h_{a,b}^0(v_{i+1}) - h_{a,b}^0(v_i)$ is independent of $\varepsilon$ and strictly positive (if $D = 0$, $h_{a,b}^\varepsilon(v_i) \equiv h_{a,b}^\varepsilon(v_{i+1})$, contradicting opposite signs). Thus $q_2^\varepsilon = v_i + s_\varepsilon(v_{i+1}-v_i)$ with affine rational parameter $s_\varepsilon = (-h_{a,b}^0(v_i) + \varepsilon_b - \varepsilon_a)/D$, supporting $O(1)$ same-edge ordering and converging to $\std(q_2^\varepsilon) = v_i + s_0(v_{i+1}-v_i) \in e$ with $\|a-\std(q_2^\varepsilon)\| = \|b-\std(q_2^\varepsilon)\|$.

\emph{Power centers $F_3^\varepsilon$, non-degeneracy, and sorting.} Take distinct $a,b,c \in V$. If $a,b,c$ are collinear with $b-a = \lambda(c-a)$ ($\lambda \notin \{0,1\}$), then $h_{a,b}^\varepsilon(q) - \lambda h_{a,c}^\varepsilon(q) = \lambda(1-\lambda)\|c-a\|^2 + (1-\lambda)\varepsilon_a - \varepsilon_b + \lambda\varepsilon_c$, whose constant term $\lambda(1-\lambda)\|c-a\|^2$ is nonzero (and whose $\varepsilon_b$ coefficient is $-1$), so the parallel lines $\ell_\varepsilon(a,b)$ and $\ell_\varepsilon(a,c)$ are disjoint on $(0,\varepsilon_0(P))$ and no $F_3^\varepsilon[a,b,c]$ exists. For non-collinear $a,b,c$, $\det(b-a,c-a) \neq 0$ and the unique intersection $p_\varepsilon = F_3^\varepsilon[a,b,c] = p_0 + \Delta p$ ($p_0$ the circumcenter of $\triangle abc$) satisfies $2(b-a)\cdot\Delta p = \varepsilon_b - \varepsilon_a$ and $2(c-a)\cdot\Delta p = \varepsilon_c - \varepsilon_a$, verified directly from $\Delta p = \frac{1}{2\det(b-a,c-a)}(\varepsilon_a(c-b)^\perp - \varepsilon_b(c-a)^\perp + \varepsilon_c(b-a)^\perp)$ using $x\cdot y^\perp = -\det(x,y)$. For any edge $e$ with nonzero normal $\mathbf{n}_e$, if $\mathbf{n}_e \cdot \Delta p \equiv 0$, the coefficients of $\varepsilon_b$ and $\varepsilon_c$ vanish, forcing $(b-a) \parallel \mathbf{n}_e \parallel (c-a)$, contradicting non-collinearity; thus $p_\varepsilon \notin \partial P$ (strict general position~(2)). For $d \in V \setminus \{a,b,c\}$, $h_{d,a}^\varepsilon(p_\varepsilon)$ contains $\varepsilon_d$ with coefficient $+1$ (absent from $p_\varepsilon$), ruling out $4$-way ties (strict general position~(3)).

For $v' \in V \cap \partial P^\circ(a,b)$, set $g_{v'}^\varepsilon(x) := d_\varepsilon^2(v',x) - d_\varepsilon^2(a,x)$. If $a,v',b$ are collinear, convexity places $v' \in \overline{ab}^\circ$, so $\|v'-x\|^2 < \|a-x\|^2$ everywhere on $\ell(a,b)$, giving $g_{v'}^\varepsilon(q_1^\varepsilon), g_{v'}^\varepsilon(q_2^\varepsilon) < 0$ (collinear $w \in V \cap \partial P^\circ(b,a)$ is symmetric). Otherwise clockwise order gives $\det(b-a,v'-a) > 0$; parametrizing $\ell_\varepsilon(a,b)$ by $x(\tau) = q_1^\varepsilon + \tau\mathbf{u}$ ($\mathbf{u} := (b-a)^\perp$, pointing from $q_1^\varepsilon$ to $q_2^\varepsilon$) yields $\frac{d}{d\tau} g_{v'}^\varepsilon(x(\tau)) = 2(a-v')\cdot\mathbf{u} = -2\det(b-a,v'-a) < 0$. Hence $g_{v'}^\varepsilon$ strictly decreases along $[q_1^\varepsilon,q_2^\varepsilon]$, so $F_3^\varepsilon[a,b,v'] \in \operatorname{int}(P) \iff g_{v'}^\varepsilon(q_1^\varepsilon) > 0 \land g_{v'}^\varepsilon(q_2^\varepsilon) < 0$ ($O(1)$ time). Ordering $L[a,b]$ by the $3$-term linear key $\mathbf{u}\cdot p_\varepsilon$ has no ties across distinct witnesses $w_1 \neq w_2 \in V \setminus \{a,b\}$, since $\mathbf{u}\cdot p_1(\varepsilon)$ contains $\varepsilon_{w_1}$ with nonzero coefficient $\frac{\|\mathbf{u}\|^2}{2\det(b-a,w_1-a)}$ whereas $\mathbf{u}\cdot p_2(\varepsilon)$ does not. All expressions $s_\varepsilon$, $p_0$, $\Delta p$, $\mathbf{u}\cdot p_\varepsilon$, and $\|u-\std(p_\varepsilon)\|^2$ are rational in vertex coordinates.

\proofsubparagraph*{Part~(2): Limit Commutation and Candidate Radii.}
Monotonicity of $\std(\cdot)$ is immediate from $\bigcup_{0<\varepsilon<\delta} X(\varepsilon) \subseteq \bigcup_{0<\varepsilon<\delta} Y(\varepsilon)$. For finite unions, monotonicity gives $\std(X_\varepsilon) \cup \std(Y_\varepsilon) \subseteq \std(X_\varepsilon \cup Y_\varepsilon)$; conversely, any $q \in \std(X_\varepsilon \cup Y_\varepsilon)$ is the limit of $q_m \in X(\varepsilon_m) \cup Y(\varepsilon_m)$ ($\varepsilon_m \to 0^+$), and passing to a subsequence lying wholly in $X(\varepsilon_m)$ or wholly in $Y(\varepsilon_m)$ gives $q \in \std(X_\varepsilon) \cup \std(Y_\varepsilon)$. For convex hulls $K(\varepsilon) = \operatorname{conv}\{z_1(\varepsilon),\dots,z_r(\varepsilon)\}$ with $z_j(\varepsilon) \to z_j^*$, any limit of $q_m = \sum_j \lambda_{m,j} z_j(\varepsilon_m)$ has a subsequence with $\lambda_{m,j} \to \lambda_j^*$ (simplex compactness), giving $q = \sum_j \lambda_j^* z_j^* \in \operatorname{conv}\{z_1^*,\dots,z_r^*\}$; the reverse inclusion follows by taking $\sum_j \lambda_j z_j(\varepsilon) \to \sum_j \lambda_j z_j^*$.

Consequently, every $\varepsilon$-partition commutes with $\std(\cdot)$:
\begin{itemize}
  \item \emph{Top-level:} $P = R_R^\varepsilon(u,p'_\varepsilon) \cup R_L^\varepsilon(v',p'_\varepsilon) \cup R_2^\varepsilon(v',u,p'_\varepsilon)$ gives $P = \std(R_R^\varepsilon) \cup \std(R_L^\varepsilon) \cup \std(R_2^\varepsilon)$.
  \item \emph{Two-site and base splits:} Because $a$ and $b$ lie on opposite open half-planes of $\ell_\varepsilon(a,b)$, for $\mathbf{u}\cdot p_\varepsilon \le \mathbf{u}\cdot p'_\varepsilon$ on $[q_1^\varepsilon,q_2^\varepsilon]$ we have the exact set identity $R_2^\varepsilon(a,b,p_\varepsilon) = A(\varepsilon) \cup B(\varepsilon) \cup \triangle(a,p_\varepsilon,p'_\varepsilon) \cup \triangle(b,p_\varepsilon,p'_\varepsilon)$ (where $A(\varepsilon),B(\varepsilon)$ are $R_2^\varepsilon(a,v',p'_\varepsilon), R_2^\varepsilon(v',b,p'_\varepsilon)$ for $p'_\varepsilon = F_3^\varepsilon[a,b,v']$, and $R_R^\varepsilon(a,q_2^\varepsilon), R_L^\varepsilon(b,q_2^\varepsilon)$ for $p'_\varepsilon = q_2^\varepsilon$), so $\std(R_2^\varepsilon(a,b,p_\varepsilon)) = \std(A_\varepsilon) \cup \std(B_\varepsilon) \cup \triangle(a,\std(p_\varepsilon),\std(p'_\varepsilon)) \cup \triangle(b,\std(p_\varepsilon),\std(p'_\varepsilon))$.
  \item \emph{Single-site splits:} For $R_R^\varepsilon(a,p_\varepsilon)$ split at $p'_\varepsilon = F_2^\varepsilon[v',a] \in \partial P^\circ(v',p_\varepsilon)$, we have $R_R^\varepsilon(a,p_\varepsilon) = R_2^\varepsilon(a,v',p'_\varepsilon) \cup R_R^\varepsilon(v',p'_\varepsilon) \cup \operatorname{conv}\bigl(\{a,p'_\varepsilon,p_\varepsilon\} \cup (V \cap \partial P^\circ(p'_\varepsilon,p_\varepsilon))\bigr)$; applying $\std(\cdot)$ replaces $p'_\varepsilon,p_\varepsilon$ by $\std(p'_\varepsilon),\std(p_\varepsilon)$ (symmetrically for $R_L^\varepsilon(b,p_\varepsilon) = R_L^\varepsilon(v',p'_\varepsilon) \cup R_2^\varepsilon(v',b,p'_\varepsilon) \cup \operatorname{conv}\bigl(\{b,p_\varepsilon,p'_\varepsilon\} \cup (V \cap \partial P^\circ(p_\varepsilon,p'_\varepsilon))\bigr)$).
\end{itemize}

For candidate radii, fix nonempty $U \subseteq V$ and $\varepsilon \in (0,\varepsilon_0(P))$. Since $0 < \varepsilon^{n-i} \le \varepsilon$ (as $\varepsilon_0(P) \le 1$ and $n-i \ge 1$), every $q \in C_u(\varepsilon) := \Vor_\varepsilon(U)[u]$ satisfies $\|u-q\|^2 \le d_\varepsilon^2(u,q) \le d_\varepsilon^2(w,q) \le \|w-q\|^2 + \varepsilon$ for all $w \in U$, hence $\|u-q\|^2 \le d(U,q)^2 + \varepsilon$. Each $C_u(\varepsilon)$ is a convex polygon whose vertex set $\Verts(C_u(\varepsilon)) \subseteq V \cup F_2^\varepsilon \cup F_3^\varepsilon$ has fixed symbolic identities on $(0,\varepsilon_0(P))$, so convexity of $\|u-\cdot\|^2$ gives
\[
  \max_{q \in P} d(U,q) \le \max_{u \in U} \max_{v \in \Verts(C_u(\varepsilon))} \|u-v\| \le \sqrt{\Bigl(\max_{q \in P} d(U,q)\Bigr)^2 + \varepsilon}.
\]
Letting $\varepsilon \to 0^+$ yields $\max_{q \in P} d(U,q) = \max_{u \in U} \max_{v \in \Verts(C_u(\varepsilon))} \|u-\std(v)\| \in \mathcal{F}^\varepsilon$.

\proofsubparagraph*{Part~(3): $\varepsilon$-Isolation, Rank Induction, and Top-Level Exactness.}
For $a \neq s \in V$, $f_{a,s}^\varepsilon(x) := d_\varepsilon^2(a,x) - d_\varepsilon^2(s,x)$ is affine with $f_{a,s}^\varepsilon(a) < 0 < f_{a,s}^\varepsilon(s)$, yielding two tools on $(0,\varepsilon_0(P))$:
\begin{itemize}
  \item \emph{Burn-path property:} if $f_{a,s}^\varepsilon(p) \le 0$, then $f_{a,s}^\varepsilon \le 0$ on $\overline{ap}$ and $f_{a,s}^\varepsilon < 0$ on $\overline{ap}\setminus\{p\}$.
  \item \emph{Crossing inequality:} if $z = (1-\lambda)s + \lambda p \in \overline{sp}$ ($\lambda \in [0,1]$) satisfies $f_{a,s}^\varepsilon(z) \le 0$, then $\lambda > 0$ (since $f_{a,s}^\varepsilon(s) > 0$) and $0 \ge (1-\lambda)f_{a,s}^\varepsilon(s) + \lambda f_{a,s}^\varepsilon(p) \ge \lambda f_{a,s}^\varepsilon(p)$, so $f_{a,s}^\varepsilon(p) \le 0$.
\end{itemize}

\emph{$\varepsilon$-Isolation lemma.} Suppose $S \subseteq V$ satisfies $\max_{q \in \std(R_\varepsilon)} d(S,q) \le t$, and let $A(\varepsilon) = \mathcal{R}^\varepsilon(N_A,p_A(\varepsilon),(x_A(\varepsilon),y_A(\varepsilon))) \subseteq R(\varepsilon)$ be a child region with $N_A \subseteq S$ such that every $u \in N_A$ is weakly $\varepsilon$-nearest at $p_A(\varepsilon)$ among $S$ on $(0,\varepsilon_0(P))$. Then $S_A := S \cap \partial P(x_A(\varepsilon), y_A(\varepsilon))$ is $\varepsilon$-admissible for $A(\varepsilon)$ at $t$, and $\|u - \std(p_A(\varepsilon))\| \le t$ for all $u \in N_A$.
\emph{Proof of $\varepsilon$-Isolation:} Properties~(1)--(2) of $\varepsilon$-admissibility are immediate. Since $p_A(\varepsilon) \in R(\varepsilon)$, we have $\std(p_A(\varepsilon)) \in \std(R_\varepsilon)$; taking $\varepsilon \to 0^+$ in $d_\varepsilon^2(u,p_A(\varepsilon)) \le d_\varepsilon^2(s,p_A(\varepsilon))$ ($\forall s \in S$) gives $\|u-\std(p_A(\varepsilon))\| = d(S,\std(p_A(\varepsilon))) \le t$. Now fix any $q \in \std(A_\varepsilon)$, so there exist $\varepsilon_m \to 0^+$ and $q_m \in A(\varepsilon_m) \subseteq R(\varepsilon_m)$ with $q_m \to q \in \std(R_\varepsilon)$. Pick $w_m \in S$ minimizing $d_{\varepsilon_m}^2(w_m,q_m)$; passing to a subsequence with constant $w_m = w \in S$ and letting $m \to \infty$ gives $\|w-q\| = d(S,q) \le t$. If $w \in S_A$, then $d(S_A,q) \le \|w-q\| \le t$. Otherwise $w \in S \setminus S_A \subseteq \partial P^\circ(y_A(\varepsilon_m), x_A(\varepsilon_m))$, so Lemma~\ref{lem:nest}(1) forces $\overline{w q_m}$ to hit $\overline{u_m p_A(\varepsilon_m)}$ at some $z_m \in P$ with $u_m \in N_A$. Passing to a further subsequence with constant $u_m = u \in N_A$ and convergent $z_m \to z \in \overline{wq}$, the burn-path property gives $f_{u,w}^{\varepsilon_m}(z_m) \le 0$; letting $m \to \infty$ yields $\|u-z\| \le \|w-z\|$, whence $d(S_A,q) \le \|u-q\| \le \|u-z\| + \|z-q\| \le \|w-z\| + \|z-q\| = \|w-q\| \le t$.

\emph{Rank induction for Algorithm~\ref{alg:dec}.} We prove by induction on rank $2\ell + \mathbb{I}[|N|=2]$ that Algorithm~\ref{alg:dec} evaluated with $\varepsilon$-predicates and limit-radius tests stores $\DP^\varepsilon(R) = \min\{|S| : S\text{ is }\varepsilon\text{-admissible for } R(\varepsilon)\text{ at } t\}$ for every state $R(\varepsilon)$.

\emph{Direction $\DP^\varepsilon \le \mathrm{OPT}^\varepsilon$ (Parent to Children):} Let $S$ be $\varepsilon$-admissible for $R(\varepsilon)$ at $t$.
\begin{itemize}
  \item \emph{Single-site leaf ($|S|=1$):} For $R_R^\varepsilon(a,p_\varepsilon)$, $S=\{a\}$ covers $\std(R_R^\varepsilon(a,p_\varepsilon)) = \operatorname{conv}(\{a,\std(p_\varepsilon)\} \cup (V \cap \partial P^\circ(a,p_\varepsilon)))$ iff $\|a-\std(p_\varepsilon)\| \le t$ and $\|a-w\| \le t$ for all $w \in V \cap \partial P^\circ(a,p_\varepsilon)$, matching the RMQ leaf check ($\DP_R^\varepsilon = 1$; $R_L^\varepsilon$ symmetric).
  \item \emph{Right single-site split ($R_R^\varepsilon(a,p_\varepsilon)$, $p_\varepsilon = F_2^\varepsilon[a,c]$, $|S| \ge 2$):} Because $c \in \partial P^\circ(p_\varepsilon,a) \notin S$, strict general position~(2) ensures no $s \in S \setminus \{a\}$ ties $a$ at $p_\varepsilon$, while every $s \in S \setminus \{a\} \subseteq \partial P^\circ(a,p_\varepsilon)$ satisfies $f_{s,u}^\varepsilon(s) < 0$ ($\forall u \in S \setminus \{s\}$) and thus owns a neighborhood of itself on $\partial P$. Walking counterclockwise from $p_\varepsilon$ along $\partial P(a,p_\varepsilon)$, the first exit from $\Vor_\varepsilon(S)[a]$ is $p'_\varepsilon = F_2^\varepsilon[v',a] \in \partial P^\circ(v',p_\varepsilon)$ for a unique $v' \in S \setminus \{a\}$. Every fixed vertex $w \in V \cap \partial P^\circ(p'_\varepsilon,p_\varepsilon)$ lies in $\Vor_\varepsilon(S)[a] \cap \std(R_R^\varepsilon(a,p_\varepsilon))$, so taking $\varepsilon \to 0^+$ gives $\|a-w\| = d(S,w) \le t$, certifying the RMQ guard on $\partial P(p'_\varepsilon,p_\varepsilon)$. By $\varepsilon$-Isolation, $\|v'-\std(p'_\varepsilon)\| \le t$ and $S$ restricts to $\varepsilon$-admissible sets for $R_2^\varepsilon(a,v',p'_\varepsilon)$ and $R_R^\varepsilon(v',p'_\varepsilon)$ overlapping in $\{v'\}$, so induction gives $\DP_R^\varepsilon[a][c] \le |S|$.
  \item \emph{Left single-site split ($R_L^\varepsilon(b,p_\varepsilon)$, $p_\varepsilon = F_2^\varepsilon[c,b]$, $|S| \ge 2$):} Symmetrically, $c \notin S$, walking clockwise from $p_\varepsilon$ along $\partial P(p_\varepsilon,b)$ hits first exit $p'_\varepsilon = F_2^\varepsilon[b,v'] \in \partial P^\circ(p_\varepsilon,v')$ for unique $v' \in S \setminus \{b\}$ with $\|b-w\| \le t$ on $V \cap \partial P^\circ(p_\varepsilon,p'_\varepsilon)$ and $\|v'-\std(p'_\varepsilon)\| \le t$, and $\varepsilon$-Isolation restricts $S$ to $R_L^\varepsilon(v',p'_\varepsilon)$ and $R_2^\varepsilon(v',b,p'_\varepsilon)$, giving $\DP_L^\varepsilon[b][c] \le |S|$.
  \item \emph{Two-site state ($R_2^\varepsilon(a,b,p_\varepsilon)$):} Since $S \setminus \{a,b\} \subseteq \partial P^\circ(a,b)$ contains no witness $w \in \partial P^\circ(b,a)$ of $p_\varepsilon$, strict general position~(2)--(3) makes $\{a,b\}$ strictly $\varepsilon$-nearest at $p_\varepsilon$ among $S$. Walking along $[p_\varepsilon,q_2^\varepsilon] \subseteq R_2^\varepsilon(a,b,p_\varepsilon)$: if some site in $S \setminus \{a,b\}$ meets $[p_\varepsilon,q_2^\varepsilon]$, the first tie occurs at $p'_\varepsilon = F_3^\varepsilon[a,b,v'] \in \operatorname{int}(P)$ for unique $v' \in S \setminus \{a,b\}$ with $\mathbf{u}\cdot p_\varepsilon < \mathbf{u}\cdot p'_\varepsilon$, and $\varepsilon$-Isolation gives $\|v'-\std(p'_\varepsilon)\| \le t$ plus $\varepsilon$-admissible child sets for $R_2^\varepsilon(a,v',p'_\varepsilon), R_2^\varepsilon(v',b,p'_\varepsilon)$ overlapping in $\{v'\}$; otherwise $q_2^\varepsilon \in \Vor_\varepsilon(S)[a] \cap \Vor_\varepsilon(S)[b]$, and $\varepsilon$-Isolation gives $\|a-\std(q_2^\varepsilon)\| \le t$ plus $\varepsilon$-admissible child sets for $R_R^\varepsilon(a,q_2^\varepsilon), R_L^\varepsilon(b,q_2^\varepsilon)$. Induction gives $\DP_2^\varepsilon(a,b,p_\varepsilon) \le |S|$.
\end{itemize}

\emph{Direction $\mathrm{OPT}^\varepsilon \le \DP^\varepsilon$ (Children to Parent / Gluing):} If Algorithm~\ref{alg:dec} sets $\DP_R^\varepsilon[a][c] \leftarrow 1$ at a single-site leaf, the RMQ guard places $\{a,\std(p_\varepsilon)\} \cup (V \cap \partial P^\circ(a,p_\varepsilon))$ inside $B(a,t)$, so Part~(2) and disk convexity cover $\std(R_R^\varepsilon(a,p_\varepsilon))$, making $S=\{a\}$ $\varepsilon$-admissible ($R_L^\varepsilon$ symmetric). Otherwise, let $S_A, S_B$ be $\varepsilon$-admissible for children $A(\varepsilon), B(\varepsilon)$ of parent $R(\varepsilon)$ with $d(N,\std(p_\varepsilon)) \le t$, and set $S := S_A \cup S_B$. Clearly $N \subseteq S \subseteq V \cap \partial P(x(\varepsilon),y(\varepsilon))$ and $|S| \le |S_A| + |S_B| - |N_A \cap N_B|$. We verify weak $\varepsilon$-nearness of $N$ at $p_\varepsilon$ among $S$ and unperturbed coverage of $\std(R_\varepsilon)$ in time $t$ for all four transitions:
\begin{itemize}
  \item \emph{Two-site split ($R_2^\varepsilon(a,b,p_\varepsilon)$ at $p'_\varepsilon = F_3^\varepsilon[a,b,v']$, $\mathbf{u}\cdot p_\varepsilon \le \mathbf{u}\cdot p'_\varepsilon$, $\|v'-\std(p'_\varepsilon)\| \le t$):} Here $A(\varepsilon) = R_2^\varepsilon(a,v',p'_\varepsilon)$ and $B(\varepsilon) = R_2^\varepsilon(v',b,p'_\varepsilon)$. Since $\mathbf{u}\cdot p_\varepsilon \le \mathbf{u}\cdot p'_\varepsilon$, $g_{v'}^\varepsilon(p_\varepsilon) \ge 0$, so $f_{a,v'}^\varepsilon(p_\varepsilon) = f_{b,v'}^\varepsilon(p_\varepsilon) = -g_{v'}^\varepsilon(p_\varepsilon) \le 0$.
  For $s \in S_A \cap \partial P^\circ(a,v')$, $\overline{sp_\varepsilon} \cup [q_1^\varepsilon,p_\varepsilon]$ joins $s$ to $q_1^\varepsilon$ alternating with $(a,v')$ and meets $\overline{ap'_\varepsilon} \cup \overline{v'p'_\varepsilon}$ at $x$. On $[q_1^\varepsilon,p'_\varepsilon)$, $g_{v'}^\varepsilon > 0$ excludes $\overline{v'p'_\varepsilon}$ (where $g_{v'}^\varepsilon \le 0$ by the burn-path property), while $h_{a,b}^\varepsilon < 0$ on $\overline{ap'_\varepsilon}\setminus\{p'_\varepsilon\}$ excludes $[q_1^\varepsilon,p_\varepsilon]\setminus\{p'_\varepsilon\}$; hence $x \in \overline{sp_\varepsilon}$. If $x \in \overline{up'_\varepsilon}$ ($u \in \{a,v'\}$), the burn-path property in $S_A$ gives $f_{u,s}^\varepsilon(x) \le 0$, the crossing inequality yields $f_{u,s}^\varepsilon(p_\varepsilon) \le 0$, and adding $f_{a,u}^\varepsilon(p_\varepsilon) \le 0$ gives $f_{a,s}^\varepsilon(p_\varepsilon) \le 0$.
  For $s \in S_B \cap \partial P^\circ(v',b)$, $\overline{sp_\varepsilon} \cup [q_1^\varepsilon,p_\varepsilon]$ joins $s$ to $q_1^\varepsilon$ alternating with $(v',b)$ and meets $\overline{v'p'_\varepsilon} \cup \overline{bp'_\varepsilon}$ at $x$. On $[q_1^\varepsilon,p'_\varepsilon)$, $d_\varepsilon^2(v',\cdot) - d_\varepsilon^2(b,\cdot) = g_{v'}^\varepsilon > 0$ excludes $\overline{v'p'_\varepsilon}$ (where $d_\varepsilon^2(v',\cdot) \le d_\varepsilon^2(b,\cdot)$), while $h_{a,b}^\varepsilon > 0$ on $\overline{bp'_\varepsilon}\setminus\{p'_\varepsilon\}$ excludes $[q_1^\varepsilon,p_\varepsilon]\setminus\{p'_\varepsilon\}$; hence $x \in \overline{sp_\varepsilon}$, giving $f_{u,s}^\varepsilon(p_\varepsilon) \le 0$ for $u \in \{v',b\}$ and thus $f_{b,s}^\varepsilon(p_\varepsilon) = f_{a,s}^\varepsilon(p_\varepsilon) \le 0$.
  By Part~(2), $\std(R_2^\varepsilon(a,b,p_\varepsilon)) = \std(A_\varepsilon) \cup \std(B_\varepsilon) \cup \triangle(a,\std(p_\varepsilon),\std(p'_\varepsilon)) \cup \triangle(b,\std(p_\varepsilon),\std(p'_\varepsilon))$; the two limit triangles have vertices in $B(a,t)$ and $B(b,t)$ respectively, so disk convexity covers $\std(R_2^\varepsilon(a,b,p_\varepsilon))$ in time $t$.
  \item \emph{Base split ($R_2^\varepsilon(a,b,p_\varepsilon)$ at $q_2^\varepsilon = F_2^\varepsilon[a,b]$, $\|a-\std(q_2^\varepsilon)\| \le t$):} Here $A(\varepsilon) = R_R^\varepsilon(a,q_2^\varepsilon)$ and $B(\varepsilon) = R_L^\varepsilon(b,q_2^\varepsilon)$. For $s \in S_A \cap \partial P^\circ(a,q_2^\varepsilon)$, $\overline{sp_\varepsilon} \cup [q_1^\varepsilon,p_\varepsilon]$ hits $\overline{aq_2^\varepsilon}$ at $x$; since $h_{a,b}^\varepsilon < 0$ on $\overline{aq_2^\varepsilon}\setminus\{q_2^\varepsilon\}$, $x \in \overline{sp_\varepsilon}$, so burn-path plus crossing yields $f_{a,s}^\varepsilon(p_\varepsilon) \le 0$. For $s \in S_B \cap \partial P^\circ(q_2^\varepsilon,b)$, $\overline{sp_\varepsilon} \cup [q_1^\varepsilon,p_\varepsilon]$ hits $\overline{bq_2^\varepsilon}$ at $x$; since $h_{a,b}^\varepsilon > 0$ on $\overline{bq_2^\varepsilon}\setminus\{q_2^\varepsilon\}$, $x \in \overline{sp_\varepsilon}$, giving $f_{b,s}^\varepsilon(p_\varepsilon) = f_{a,s}^\varepsilon(p_\varepsilon) \le 0$. Part~(2) and disk convexity on $\triangle(a,\std(p_\varepsilon),\std(q_2^\varepsilon)) \cup \triangle(b,\std(p_\varepsilon),\std(q_2^\varepsilon))$ cover $\std(R_2^\varepsilon(a,b,p_\varepsilon))$ in time $t$.
  \item \emph{Right single-site split ($R_R^\varepsilon(a,p_\varepsilon)$ at $v' \in V \cap \partial P^\circ(a,p_\varepsilon)$, $p'_\varepsilon = F_2^\varepsilon[v',a] \in \partial P^\circ(v',p_\varepsilon)$, $\|v'-\std(p'_\varepsilon)\| \le t$, RMQ guard on $\partial P(p'_\varepsilon,p_\varepsilon)$):} Here $A(\varepsilon) = R_R^\varepsilon(v',p'_\varepsilon)$ and $B(\varepsilon) = R_2^\varepsilon(a,v',p'_\varepsilon)$. Since $p_\varepsilon \in \partial P^\circ(p'_\varepsilon,a)$ lies on the $h_{v',a}^\varepsilon > 0$ side of $\ell_\varepsilon(v',a)$, we have $f_{a,v'}^\varepsilon(p_\varepsilon) = -h_{v',a}^\varepsilon(p_\varepsilon) < 0$. For $s \in S_A \cap \partial P^\circ(v',p'_\varepsilon)$, alternating endpoints $v',s,p'_\varepsilon,p_\varepsilon$ force $\overline{sp_\varepsilon}$ to hit $\overline{v'p'_\varepsilon}$ at $x$, giving $f_{v',s}^\varepsilon(p_\varepsilon) \le 0$ and $f_{a,s}^\varepsilon(p_\varepsilon) = f_{a,v'}^\varepsilon(p_\varepsilon) + f_{v',s}^\varepsilon(p_\varepsilon) < 0$. For $s \in S_B \cap \partial P^\circ(a,v')$, alternating endpoints $a,s,v',p_\varepsilon$ force $\overline{sp_\varepsilon}$ to hit $\overline{ap'_\varepsilon} \cup \overline{v'p'_\varepsilon}$ at $x$, giving $f_{u,s}^\varepsilon(p_\varepsilon) \le 0$ ($u \in \{a,v'\}$) and $f_{a,s}^\varepsilon(p_\varepsilon) \le 0$. By Part~(2) and the RMQ guard, all vertices of the limit residual $\operatorname{conv}(\{a,\std(p'_\varepsilon),\std(p_\varepsilon)\} \cup (V \cap \partial P^\circ(p'_\varepsilon,p_\varepsilon)))$ lie in $B(a,t)$, so disk convexity covers $\std(R_R^\varepsilon(a,p_\varepsilon))$ in time $t$.
  \item \emph{Left single-site split ($R_L^\varepsilon(b,p_\varepsilon)$ at $v' \in V \cap \partial P^\circ(p_\varepsilon,b)$, $p'_\varepsilon = F_2^\varepsilon[b,v'] \in \partial P^\circ(p_\varepsilon,v')$, $\|v'-\std(p'_\varepsilon)\| \le t$, RMQ guard on $\partial P(p_\varepsilon,p'_\varepsilon)$):} Here $A(\varepsilon) = R_L^\varepsilon(v',p'_\varepsilon)$ and $B(\varepsilon) = R_2^\varepsilon(v',b,p'_\varepsilon)$. Since $p_\varepsilon \in \partial P^\circ(b,p'_\varepsilon)$ lies on the $h_{b,v'}^\varepsilon < 0$ side of $\ell_\varepsilon(b,v')$, $f_{b,v'}^\varepsilon(p_\varepsilon) = h_{b,v'}^\varepsilon(p_\varepsilon) < 0$. Alternating endpoints $p_\varepsilon,p'_\varepsilon,s,v'$ (for $s \in S_A \cap \partial P^\circ(p'_\varepsilon,v')$) and $p_\varepsilon,v',s,b$ (for $s \in S_B \cap \partial P^\circ(v',b)$) force $\overline{sp_\varepsilon}$ to hit $\overline{v'p'_\varepsilon}$ or $\overline{v'p'_\varepsilon} \cup \overline{bp'_\varepsilon}$, yielding $f_{b,s}^\varepsilon(p_\varepsilon) \le 0$. By Part~(2) and the RMQ guard, the limit residual $\operatorname{conv}(\{b,\std(p_\varepsilon),\std(p'_\varepsilon)\} \cup (V \cap \partial P^\circ(p_\varepsilon,p'_\varepsilon)))$ lies in $B(b,t)$, covering $\std(R_L^\varepsilon(b,p_\varepsilon))$ in time $t$.
\end{itemize}
This completes the rank induction.

\emph{Top-level equation~\eqref{eq:top}.} Case $\opt(t) = 1$ is Lemma~\ref{lem:rmq}(1). If $2 \le |U^*| = \opt(t) < \infty$, pick $u \in U^*$; walking clockwise from $u$, the first exit from $\Vor_\varepsilon(U^*)[u]$ is $p'_\varepsilon = F_2^\varepsilon[u,v'] = q_1^\varepsilon(v',u)$ for a unique $v' \in U^* \setminus \{u\}$ with $\|u-w\| \le t$ on $V \cap \partial P^\circ(u,p'_\varepsilon)$ and $\|u-\std(p'_\varepsilon)\| \le t$; $\varepsilon$-Isolation restricts $U^*$ to $\varepsilon$-admissible sets for $R_L^\varepsilon(v',p'_\varepsilon)$ and $R_2^\varepsilon(v',u,p'_\varepsilon)$ overlapping in $\{v'\}$, bounding~\eqref{eq:top} by $|U^*|$. Conversely, any finite $(u,v')$ in~\eqref{eq:top} yields $U = S_A \cup S_B$ of size $\le |S_A| + |S_B| - 1$ covering $\std(R_L^\varepsilon(v',p'_\varepsilon)) \cup \std(R_2^\varepsilon(v',u,p'_\varepsilon))$, while $u \in S_B$ covers $\std(R_R^\varepsilon(u,p'_\varepsilon)) = \operatorname{conv}(\{u,\std(p'_\varepsilon)\} \cup (V \cap \partial P^\circ(u,p'_\varepsilon)))$ by disk convexity; by Part~(2), $P = \std(R_R^\varepsilon) \cup \std(R_L^\varepsilon) \cup \std(R_2^\varepsilon)$, so $U$ burns $P$ in time $t$, proving $\DEC^\varepsilon(t) = \opt(t)$.
\end{proof}

\section{Degeneracy Analysis and Minor Notes on \texorpdfstring{\cite{BEL24}}{[BEL24]}}\label{app:gap}

\begin{figure}[htbp]
\centering
\begin{tikzpicture}[scale=0.56]
  \draw[thick, fill=gray!8] (0,1.5) -- (2,0.5) -- (2,5) -- (5,5) -- (5,-1) -- (0,-0.5) -- cycle;
  \fill[blue!14, opacity=0.75] (2,0.5) -- (2,5) -- (5,5) -- (5,2.0) -- cycle;
  \draw[dashed, blue!70!black] (2,0.5) -- (5,2.0);
  \draw[very thick, red!75!black] plot[smooth] coordinates {(2.000,1.632) (2.300,1.619) (2.600,1.580) (3.000,1.494) (3.300,1.407) (3.605,1.303)};
  \fill[red!75!black] (2.000,1.632) circle (2.2pt);
  \fill[red!75!black] (3.605,1.303) circle (2.2pt);
  \node[font=\footnotesize, red!75!black, above left] at (2.000,1.65) {$(2,y_0)$};
  \node[font=\footnotesize, red!75!black] at (3.72,-0.18) {$(\tfrac{137}{38},\tfrac{99}{76})$};
  \draw[->, red!75!black, thin] (3.68,0.34) -- (3.61,1.20);
  \fill (0,1.5) circle (2.5pt) node[left] {$u$};
  \fill (0,-0.5) circle (2.5pt) node[left] {$v$};
  \fill (2,0.5) circle (2.5pt) node[below left] {$w$};
  \fill (2,5) circle (2.5pt) node[above left] {$z$};
  \fill (5,5) circle (2.5pt) node[above right] {$v_3$};
  \fill (5,-1) circle (2.5pt) node[below right] {$v_4$};
  \node[font=\scriptsize, blue!60!black, align=center] at (3.50,4.00) {$2$D\\pocket $A$};
  \node[font=\footnotesize, red!75!black, right] at (5.20,2.75) {$d(u,\cdot)=d(v,\cdot)=d(z,\cdot)$};
  \draw[->, red!75!black, thin] (5.20,2.75) -- (3.15,1.50);
\end{tikzpicture}
\caption{$6$-vertex simple polygon with $u=(0,1.5)$, reflex $w=(2,0.5)$, $z=(2,5)$, $v_3=(5,5)$, $v_4=(5,-1)$, and $v=(0,-0.5)$. Every $p \in A$ has $d(u,p)=d(v,p)$, and $\{p \in A : d(u,p)=d(v,p)=d(z,p)\}$ is a $1$D hyperbolic arc from $(2,y_0)=(2,\frac{11-2\sqrt{5}}{4})$ to $(\frac{137}{38},\frac{99}{76})$.}
\label{fig:gap}
\end{figure}
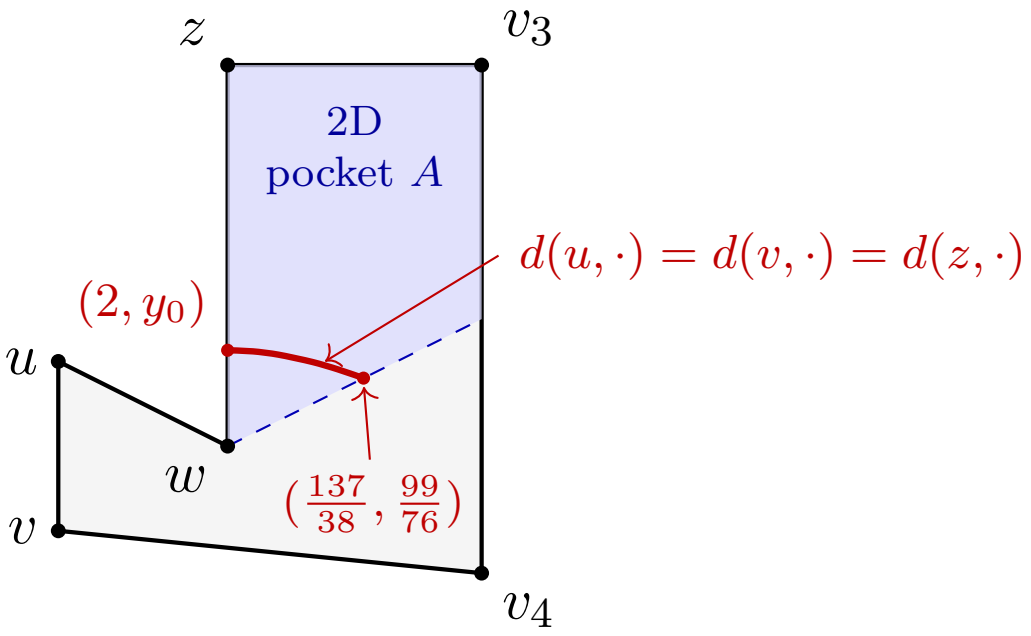

\subparagraph*{Proof of the Figure~\ref{fig:gap} Construction.}
Let $P$ be the $6$-vertex simple polygon in Figure~\ref{fig:gap}, with clockwise vertices $u = v_0 = (0,\tfrac{3}{2})$, $w = v_1 = (2,\tfrac{1}{2})$ (sole reflex vertex), $z = v_2 = (2,5)$, $v_3 = (5,5)$, $v_4 = (5,-1)$, and $v = v_5 = (0,-\tfrac{1}{2})$. Direct computation gives $\|u - w\|^2 = \|v - w\|^2 = 5$, so $d(u,w) = d(v,w) = \sqrt{5}$.

Consider the convex trapezoid $A = \{(x,y) \in P : 2 \le x \le 5,\ y \ge \tfrac{x-1}{2}\}$, bounded below by the shadow ray $y = \tfrac{1}{2} + \tfrac{1}{2}(x-2)$ extending $\overline{vw}$ to $(5,2)$. For $0 \le x \le 2$, the upper boundary is edge $v_0 v_1$ along $y = \tfrac{3}{2} - \tfrac{1}{2}x$. For any $p = (x,y) \in A$ with $x > 2$, $\overline{vp}$ and $\overline{up}$ cross $x = 2$ at $y_{vp} = -\tfrac{1}{2} + \tfrac{2}{x}(y+\tfrac{1}{2}) \ge \tfrac{1}{2}$ and $y_{up} = \tfrac{3}{2} + \tfrac{2}{x}(y-\tfrac{3}{2}) \ge \tfrac{5}{2} - \tfrac{4}{x} > \tfrac{1}{2}$, with strict inequality on $y_{vp}$ whenever $y > \tfrac{x-1}{2}$. Any segment crossing $x=2$ above $\tfrac{1}{2}$ exits $P$ immediately left of $x=2$, while on $y = \tfrac{x-1}{2}$ the segment $\overline{vp}$ passes through $w$; similarly any path from $u$ or $v$ to $(2,y) \in A$ passes through $w$. Because $w$ is the sole reflex vertex, $d(u,p) = d(v,p) = \sqrt{5} + \|p - w\|$ on all of $A$, whereas $d(z,p) = \|p - z\|$ by convexity of $A$. Hence $p \in A$ is equidistant from $\{u,v,z\}$ iff $f(x,y) := \|p - z\| - \|p - w\| - \sqrt{5} = 0$.

Since $f(w) = \tfrac{9}{2} - \sqrt{5} > 0$ and $f(z) = -\tfrac{9}{2} - \sqrt{5} < 0$, the zero set avoids $\{w,z\}$. On $\partial A$: along $x = 2$ ($y \in [\tfrac{1}{2}, 5]$), $f(2,y) = (5-y) - (y-\tfrac{1}{2}) - \sqrt{5} = 0$ has the unique root $y_0 = \tfrac{11 - 2\sqrt{5}}{4} \in (\tfrac{1}{2}, 5)$; along the lower ray $p(s) = w + s(2,1)$ ($s \in [0,\tfrac{3}{2}]$), $\|p(s)-w\| = s\sqrt{5}$ and $4s^2 + (s - \tfrac{9}{2})^2 = 5(s+1)^2 \iff 19s = \tfrac{61}{4} \iff s = \tfrac{61}{76} \in (0,\tfrac{3}{2})$, giving $p(\tfrac{61}{76}) = (\tfrac{137}{38}, \tfrac{99}{76})$ with $f(p(s)) > 0$ for $s < \tfrac{61}{76}$ and $f(p(s)) < 0$ for $s > \tfrac{61}{76}$. On $A \setminus \{w,z\}$, $f$ is smooth with $\frac{\partial f}{\partial y} = \frac{y-5}{\|p-z\|} - \frac{y-\frac{1}{2}}{\|p-w\|} < 0$ strictly (as $y \in [\tfrac{1}{2},5]$). For $x \in [2,\tfrac{137}{38}]$, $f(x,\tfrac{x-1}{2}) \ge 0 > f(x,5)$, while for $x > \tfrac{137}{38}$, $f(x,y) < 0$ throughout. By the implicit function theorem, $\{p \in A : f(p) = 0\}$ is a smooth $1$D hyperbolic arc connecting $(2,y_0)$ to $(\tfrac{137}{38}, \tfrac{99}{76})$.

Moreover, no unperturbed triple tie of $\{u,v,z\}$ lies in $P \setminus A$: for $p = (x,y) \in P \setminus A$ with $x > 2$, $v$ sees $p$ directly and $d(v,p) < d(u,p)$ (either both $u,v$ see $p$ with $y \le \tfrac{3-x}{2} < \tfrac{1}{2}$, or $\pi(u,p)$ bends at $w$ giving $d(u,p) = \sqrt{5} + \|w-p\| > \|v-p\| = d(v,p)$); for $p \in P \setminus A$ with $x \le 2$, any $p$ on $x=2$ has $y < \tfrac{1}{2}$ where $d(v,p) < d(u,p)$, while $b(u,v) \cap \{x < 2\} = [0,2) \times \{\tfrac{1}{2}\}$, on which $d(u,p) < \sqrt{5} < \tfrac{9}{2} < d(z,p)$ (in all of $P$, $b(u,v) \cap \{x \le 2\} = ([0,2]\times\{\tfrac{1}{2}\}) \cup (\{2\}\times[\tfrac{1}{2},5])$). Under distinct additive weights $d_\varepsilon(v_i,q) = d(v_i,q) + \varepsilon_i$ with $\varepsilon_u \neq \varepsilon_v$, $d_\varepsilon(u,q) \neq d_\varepsilon(v,q)$ throughout $A$; hence for any sequence of perturbed triple vertices $p_m \in P$ with $\max_i |\varepsilon_i^{(m)}| \to 0$ and $\varepsilon_u^{(m)} \neq \varepsilon_v^{(m)}$, every $p_m$ lies in $P \setminus A$, and by compactness and continuity every accumulation point lies in $\overline{P \setminus A} \cap \{p \in A : f(p) = 0\} = \{(\tfrac{137}{38}, \tfrac{99}{76})\}$.

\subparagraph*{Minor Notes on~\cite{BEL24}.}
Three minor details in~\cite{BEL24} (pp.~118, 121--125): (i)~ERA Step~4 omits the explicit radius check $d(u,p') \le t(p_0)$ (implicit in~\cite{BEL24}, \S3.3); (ii)~Corollary~2 (p.~118) states a strict inequality against the supremum on an open arc, failing at the larger endpoint by continuity; and (iii)~Appendix~B (p.~123) prints the reciprocal sine ratio relative to its figure, while Appendix~D (Theorem~10, Case~1, p.~125) writes $\partial P(p,u)$ for $\partial P(p,p')$.

\end{document}